\documentclass[12pt]{article}
\usepackage[margin=1in]{geometry}
\usepackage{amsmath,amssymb,amsthm,booktabs,graphicx}
\usepackage[round,authoryear]{natbib}
\usepackage{setspace,microtype,placeins}
\usepackage[hidelinks]{hyperref}
\newcommand{\E}{\mathbb E}
\newcommand{\norm}[1]{\lVert#1\rVert}
\DeclareMathOperator*{\argmin}{arg\,min}
\renewcommand{\Pr}{\operatorname{Pr}}
\theoremstyle{definition}
\newtheorem{assumption}{Assumption}
\theoremstyle{plain}
\newtheorem{theorem}{Theorem}
\newtheorem{corollary}{Corollary}

\title{Extrapolation and Partial Identification in Causal Inference with Multivariate Continuous Treatments under Positivity Violations}
\author{
Zhuochao Huang\thanks{Department of Biostatistics, MD Anderson Cancer Center. Corresponding author: Zhuochao Huang (\href{mailto:ZHuang8@mdanderson.org}{\texttt{ZHuang8@mdanderson.org}})}
\quad
Joseph Antonelli\thanks{Department of Biostatistics, University of Oslo}
}
\date{}
\hypersetup{pdftitle={Extrapolation and Partial Identification in Causal Inference with Multivariate Continuous Treatments under Positivity Violations},pdfauthor={Zhuochao Huang and Joseph Antonelli}}
\begin{document}
\maketitle

\begin{abstract}
    Positivity violations pose a fundamental challenge to causal inference with multivariate continuous treatments, as interventions can generate treatment combinations that are poorly represented in the observed data or lie outside their support. Existing approaches often address this problem by modifying the target estimand or imposing strong assumptions on the exposure--response relationship. We propose a framework for extrapolation and partial identification that preserves the original causal estimand while leveraging response trends learned from the observed data. Our approach uses Bayesian nonparametric regression to flexibly estimate the mean response within the observed support and lower-dimensional posterior summaries to guide extrapolation beyond regions of adequate positivity. We derive bounds on causal effects by imposing Lipschitz conditions on deviations from the response summary rather than on the mean response itself. We develop a data-driven procedure for selecting response summaries that balances estimation and extrapolation uncertainty. Focusing on modified treatment policies, we establish consistency of the estimated bounds and asymptotic coverage of the true policy effect under appropriate conditions. Simulation studies demonstrate that incorporating response trends can yield more informative intervals while maintaining coverage. We apply the proposed methodology to study the effects of fine particulate matter mixtures on stroke hospitalizations in the United States.
\end{abstract}

\medskip
\noindent\textbf{Key words}\quad Exposure mixtures, Modified treatment policies, Limited overlap, Posterior summarization, Sensitivity analysis.

\section{Introduction}

An important area of research in environmental epidemiology is to study the causal effect of multiple environmental pollutants, also referred to as environmental mixtures \citep{keil2020quantile, carone2020pursuit, antonelli2025robust}. Evaluating the effects of policies on environmental mixtures often requires estimating exposure--response relationships at joint exposure values that are poorly represented in the observed data or lie outside their support \citep{antonelli2024causal, rudolph2026everything}, commonly referred to as positivity violations. One way to partially address this issue is through modified treatment policies, which apply a rule to each individual's observed treatment and can be designed to reduce assignments to unsupported values \citep{haneuse2013estimation}. However, these policies can still generate joint exposure values that are rare or unobserved, particularly with multivariate continuous treatments, even when each component remains within its observed range.

A common alternative for handling positivity violations and limited support is to change the estimand by altering the target population or the intervention. Trimming restricts the target population to individuals with sufficient overlap \citep{crump2009dealing}, whereas feasible treatment policies constrain individual assignments based on the observed treatment distribution \citep{van2007causal,bao2025feasible}. \citet{huang2026multivariate} build on the ideas of exponential tilting \citep{schindl2026incremental} by proposing interventions that tilt the joint exposure distribution without extending its support. For continuous exposures, \citet{vansteelandt2025towards} defines effect summaries that give greater weight to exposure shifts for which more data are available. Although these strategies can limit reliance on extrapolation, they target a modified estimand that may not reflect the policy question of interest.

When the target policy is held fixed and some policy assignments remain unsupported or weakly supported by the observed data, estimating the policy effect requires assumptions about how the response behaves beyond the observed support. One direct route is to extrapolate through statistical modeling. \citet{nethery2019estimating}, for example, combine Bayesian tree ensembles in regions of treatment overlap with spline models to extrapolate individual causal effects into regions of non-overlap. \citet{zhu2023addressing} adopt Gaussian process priors to estimate causal effects under practical positivity violations, allowing uncertainty to increase in regions with limited overlap, while \citet{wang2024local} extend Bayesian regression tree predictions beyond the observed predictor ranges within individual terminal nodes via local Gaussian processes. \citet{arbour2026regularizing} propose a weighting approach that controls the extent of extrapolation by trading off covariate imbalance against bias arising from outcome model misspecification.

Other approaches use information beyond the conditional mean response. Under a pre-additive noise model, engression exploits the conditional response distribution to extrapolate beyond the observed support \citep{shen2025engression}, while DExtrI adapts this framework to prediction at previously unobserved combinations of covariates \citep{vsola2026distributional}. For transporting treatment effects to a target population whose covariate support extends beyond that of the study population, \citet{zivich2025synthesis} incorporate external scientific information to model how treatment effects may depart from predictions based on the observed data in regions of non-overlap.

A complementary approach is to constrain extrapolation using assumptions about the degree of smoothness in the conditional mean response. \citet{pfister2026extrapolation} require directional derivatives over the extrapolation region to remain within ranges attained on the observed support and apply Taylor expansions to obtain response bounds. Related work uses outcome smoothness to assess sensitivity to extrapolation under limited overlap \citep{ma2025sensitivity}. Lipschitz restrictions on the conditional mean response have also been used to derive sharp bounds on policy values in off-policy evaluation \citep{khan2024off} and to bound the effects of modified treatment policies \citep{koo2026causal}.

Flexible nonparametric methods, including Bayesian tree ensembles and spline regression, can capture complex exposure--response relationships within the observed support, but a good fit there does not by itself ensure reliable extrapolation \citep{king2006dangers,apley2020visualizing,wang2024local}. For example, a response may increase approximately linearly with one mixture component over its observed range. A regression tree ensemble may fit this trend closely yet predict little additional increase beyond the largest observed concentration. A policy that increases this exposure could then appear to have a small effect, even though the observed data show a clear increasing trend.

To address these issues and provide a framework for policy-relevant causal inference that is robust to positivity violations, we develop \emph{summary-guided extrapolation}, which applies to a variety of estimands, including modified treatment policies. We first fit a Bayesian nonparametric model to the observed data and apply lower-dimensional posterior summarization \citep{woody2021model} to project its fitted mean response onto a linear combination of basis functions. For policy assignments with adequate support, we evaluate response changes directly from the nonparametrically estimated mean response. For assignments outside this region, we extrapolate along the projected summary and bound its deviation from the true response under a Lipschitz condition calibrated on the observed data. We incorporate posterior uncertainty when constructing bounds on the policy effect and select a parsimonious summary based on the combined estimation and extrapolation uncertainty in that effect. We show that the proposed policy-effect bounds can be estimated consistently from the observed data and establish asymptotic coverage of the true policy effect under appropriate Lipschitz conditions. In simulations, incorporating the lower-dimensional summary yields more informative policy-effect intervals while maintaining coverage across a range of response structures and policy shifts. We apply the method to county-level data on fine particulate matter components and stroke hospitalizations across the United States.

\section{Policy effects and posterior summarization}\label{sec:summary}
\subsection{Policy effects}
Let \((Y_i,A_i,X_i)\), \(i=1,\ldots,n\), be independent and identically distributed observations of an outcome, a treatment vector, and baseline covariates.
Write \(X=(X_c,X_d)\), where \(X_c\) contains the continuous covariates and \(X_d\) the discrete covariates.
Individuals with the same joint value of \(X_d\) form a stratum, and if there are no discrete covariates, then the entire sample consists of a single stratum.
Let \(P\) denote the population distribution of \((A,X)\), with joint support \(\mathcal S=\operatorname{supp}(A,X)\).
A modified treatment policy assigns a new value of the exposure, which we denote by \(D=d(A,X)\), that depends on the observed or natural value of the exposure, as well as covariates.

For potential outcome \(Y(a)\), let \(\E\{Y(a)\mid X=x\}\) be the mean potential outcome under treatment \(a\) at covariate value \(x\).
Under standard SUTVA \citep{rubin1980randomization} and conditional mean exchangeability assumptions, \(\E\{Y(a)\mid X\}=\E(Y \mid A=a, X) \equiv f(a,X)\). Under the aforementioned assumptions, we can define the causal policy effect as
\begin{equation}\label{eq:target}
\tau=\E\{f(D,X)-f(A,X)\}.
\end{equation}
Assuming \(f\) is continuous on the observed support
within each stratum, the observed regression identifies
\(f\) throughout that support. A policy may nevertheless
assign values outside the observed support or in regions
where observations are sparse.

We specify a region of adequate positivity
\(\mathcal H\) to represent treatment--covariate
values that we regard as sufficiently supported by
the observed data.
Let \(Z=(A,X_c)\) and
\(\mathcal S_{x_d}=\operatorname{supp}(Z\mid X_d=x_d)\).
We take \(\mathcal H\) to be known, with
\[
\mathcal H
=\{(a,x):(a,x_c)\in\mathcal H_{x_d}\},
\]
where \(\mathcal H_{x_d}\) is a nonempty, closed,
and convex subset of \(\mathcal S_{x_d}\) for each
stratum \(x_d\).

\subsection{Response summaries}\label{sec:polynomial}

Exposure--response relationships often exhibit stable
trends within the observed support.
When these trends plausibly extend beyond that support,
they can inform the direction and magnitude of response
changes induced by a policy.
To exploit this information for extrapolation, we
approximate the mean response \(f\) on the observed
support by a summary \(q\). We express the response summary as a linear combination
of basis functions of the treatments and continuous
covariates \((a,x_c)\) within each stratum. The summary coefficients are estimated separately in each discrete covariate stratum, using the same
basis functions across strata. Let \(\Phi(a,x)\) collect the summary basis functions
across all strata. For a given choice of basis functions, let \(V\) denote the space of response summaries formed by linear combinations of these basis functions:
\[
\begin{aligned}
\Phi(a,x)&=\{\phi_1(a,x),\ldots,\phi_m(a,x)\}^{\top},\\
V&=\{g:g(a,x)=\Phi(a,x)^{\top}\theta,\
\theta\in\mathbb R^m\}.
\end{aligned}
\]

For a given space \(V\), the population summary \(q\)
minimizes squared approximation error under the
observed predictor distribution \(P\):
\begin{equation}\label{eq:projection}
q=\argmin_{g\in V}
\E_P\big[\{f(A,X)-g(A,X)\}^2\big].
\end{equation}
We assume that \(f\) and the basis functions are square
integrable under \(P\) and that the basis functions are
linearly independent in \(L^2(P)\).
The coefficients of \(q\) are then uniquely determined
by the response on the observed support and the
predictor distribution \(P\).
Table~\ref{tab:summary-families} gives examples of basis
functions for one treatment coordinate.

\begin{table}[!htbp]
\setlength{\belowcaptionskip}{6pt}
\centering\small
\caption{Examples of basis functions for response
summaries, illustrated for one treatment coordinate \(a\).}
\label{tab:summary-families}
\renewcommand{\arraystretch}{1.3}
\begin{tabular}{@{}p{0.20\textwidth}p{0.23\textwidth}p{0.49\textwidth}@{}}
\toprule
Function family & Basis functions & Response patterns \\
\midrule
Polynomial & \(a,\ a^2,\ a^3\)
& Linear trends, curvature, and changing curvature \\
Exponential & \(e^{\lambda a}\)
& Exponential growth or decay \\
Logarithmic & \(\log(a+c)\)
& Diminishing increases without a fixed upper limit \\
Power & \((a+c)^{\kappa}\)
& Sublinear or superlinear growth \\
\bottomrule
\end{tabular}
\end{table}
\FloatBarrier

To flexibly estimate the mean response \(f\) on the
observed support, we fit soft Bayesian additive
regression trees (SoftBART, \citealp{linero2018bayesian,linero2022softbart})
to all observations.
Following \citet{woody2021model}, we account for uncertainty
in the estimated summary $q$ by constructing a corresponding
summary \(q\) for each posterior draw of \(f\) that minimizes
the squared approximation error in \eqref{eq:projection}.

To account for differences in scale among the treatments
and continuous covariates, we define the distance between
two values \(z,z'\) of \(Z\) as
\[
\norm{z-z'}_P
=\left\{\sum_j\frac{(z_j-z'_j)^2}{\sigma_j^2(P)}\right\}^{1/2},
\]
where \(\sigma_j(P)>0\) is the standard deviation of the
\(j\)th coordinate of \(Z\) under the observed predictor
distribution \(P\).
For a policy assignment \((z,x_d)\), we choose an
anchor point \((u,x_d)\), which serves as the reference
point for extrapolation, by minimizing this distance with \(u\) given by the unique
projection
\[
u
=\argmin_{v\in\mathcal H_{x_d}}\norm{z-v}_P.
\]
When \(z\in\mathcal H_{x_d}\), we have that $u = z$, and we do not need the summary $q$ and can proceed with inference using the flexible SoftBART model. However, for values \((z,x_d)\) outside of
\(\mathcal H\), we first estimate the conditional mean response at the anchor point using our estimate of $f$. Then, we estimate the change in the mean response from the anchor point to the policy value of interest $(z, x_d)$ using the summary function $q$. Finally, we bound the corresponding change in the residual
\(r=f-q\) in terms of the distance between the anchor and policy value of interest. 

To see this more clearly, we can apply this construction and decomposition of the treatment effect to the point \((D,X)\). We denote
its anchor point by \((U,X_d)\), where \(U\) is the
projection of \(Z^{\mathrm{pol}} = (D,X_c)\) onto \(\mathcal H_{X_d}\).
We evaluate the response change from \((A,X)\) to
the anchor point using the mean response \(f\), and
extrapolate only the response change from the anchor
point to \((D,X)\).
We decompose the policy effect in \eqref{eq:target} as
\begin{equation}\label{eq:decomposition}
\begin{aligned}
\tau={}&\underbrace{\E\{f(U,X_d)-f(A,X)\}}_{\text{response change to the anchor point}}\\[8pt]
&+\underbrace{\E\{q(D,X)-q(U,X_d)\}}_{\text{summary contribution outside }\mathcal H}\\[8pt]
&+\underbrace{\E\{r(D,X)-r(U,X_d)\}}_{\text{residual contribution outside }\mathcal H}.
\end{aligned}
\end{equation}
The first term is identified from the observed data because by definition both \((U,X_d)\) and \((A,X)\) lie in the support of the data. The second term is determined by the summary function $q$, which is fitted on
the observed support. In the next section, we bound the
last term by restricting changes in the residual based on a Lipschitz smoothness condition.

\section{Extrapolation bounds}\label{sec:bounds}
\subsection{Residual smoothness}
To address the third term in the decomposition in \eqref{eq:decomposition}, we bound the rate at which
the residual \(r=f-q\) changes with the treatments
and continuous covariates (within each stratum) by a Lipschitz constant
\(L_r(x_d)\). Doing so requires the following assumption on the residual function \(r\).
\begin{assumption}\label{ass:residual}
For any predictor value \((z,x_d)\) in the union of the observed and policy supports and its anchor point \((u,x_d)\) with \(u=\argmin_{v\in\mathcal H_{x_d}}\norm{z-v}_P\), the residual function satisfies
\begin{equation}\label{eq:lipschitz}
|r(z,x_d)-r(u,x_d)|
 \leq L_r(x_d)\norm{z-u}_P,
\qquad L_r(x_d)\geq0.
\end{equation}
\end{assumption}
The constant \(L_r(x_d)\) limits how quickly the
residual function can change between a predictor value
and its anchor point within stratum \(x_d\).
By Assumption~\ref{ass:residual},
\[
|r(D,X)-r(U,X_d)|
=|r(Z^{\mathrm{pol}},X_d)-r(U,X_d)|
\leq L_r(X_d)\norm{Z^{\mathrm{pol}}-U}_P.
\]
Applying this inequality to the last term in
\eqref{eq:decomposition}, we obtain the lower and
upper policy-effect bounds, \(b^-\) and \(b^+\),
assuming the relevant expectations are finite:
\begin{equation}\label{eq:bounds}
\begin{aligned}
b^\pm={}&\E\{f(U,X_d)-f(A,X)\}\\
&+\E\{q(D,X)-q(U,X_d)\}\\
&\pm\E\{L_r(X_d)\norm{Z^{\mathrm{pol}}-U}_P\},
\end{aligned}
\end{equation}
so that \(\tau\in[b^-,b^+]\). If \((D,X)\in\mathcal H\) almost surely, the bounds have zero width and reduce to \(\tau\).

\subsection{Calibration of the Lipschitz constant}\label{sec:benchmark}
We calibrate the Lipschitz constant \(L_r(x_d)\)
using rates of residual change within the observed support.
Following \citet[][Section~3]{ma2025sensitivity}, we define
the observed-support benchmark for stratum \(x_d\) as
\begin{equation}\label{eq:benchmark}
L_r^{\mathrm{obs}}(x_d)=\sup_{z\in\mathcal S_{x_d}}
\operatorname{quantile}_{0.99}\!
\left\{\frac{|r(z,x_d)-r(Z,x_d)|}{\norm{z-Z}_P}
\ \middle|\ X_d=x_d\right\},
\end{equation}
where, for each fixed \(z\in\mathcal S_{x_d}\),
\(\operatorname{quantile}_{0.99}\{\cdot\mid X_d=x_d\}\)
denotes the 99th percentile with respect to the conditional
distribution of \(Z=(A,X_c)\) given \(X_d=x_d\) under \(P\).

We use the benchmark as a reference for
sensitivity analysis and consider Lipschitz
constants of the form
\begin{equation}\label{eq:calibration}
L_r(x_d)=\Gamma L_r^{\mathrm{obs}}(x_d),\qquad\Gamma\geq0,
\end{equation}
where \(\Gamma\) is a sensitivity parameter that must be chosen by the analyst. This requires changes in the residual function when going from the observed to the policy
supports to be no faster than \(\Gamma\) times the
corresponding benchmark from the observed support.
At \(\Gamma=1\), the benchmark itself serves as the
Lipschitz constant, which assumes that the residual function does not vary faster in the extrapolation region than in the observed region. Larger values of \(\Gamma\) allow
greater residual variation and consequently a wider range
of policy effects in \eqref{eq:bounds}.
A direct consequence of this construction is that any response trend that can be represented by the summary space \(V\) does not contribute to extrapolation uncertainty (see Appendix~\ref{app:projection}).

\section{Estimation and theoretical properties}\label{sec:estimation}

The focus in Section~\ref{sec:bounds} was on population-level quantities and deriving bounds for them in the presence of extrapolation and positivity violations; however, in practice all of these functions must be estimated using a finite sample of data. As mentioned before, we estimate $f$ using SoftBART, though any flexible, nonparametric regression technique would apply. We now discuss posterior estimation and inference for the effect bounds, explain how to select the summary function, and establish asymptotic properties of the procedure. 

\subsection{Posterior estimation of the bounds}\label{sec:posterior}
For a given summary space \(V\) and sensitivity parameter
\(\Gamma\), the effect bounds in \eqref{eq:bounds},
denoted by \(b^\pm(f,P)\), depend on the unknown response
function \(f\) and predictor distribution \(P\).
We estimate these bounds using joint posterior draws
of \(f\) and \(P\). Fitting SoftBART as described in Section~\ref{sec:polynomial}
yields a posterior distribution for \(f\) given the data
\(\mathcal D_n=\{(Y_i,A_i,X_i):i=1,\ldots,n\}\).
To account for uncertainty in \(P\), we use the Bayesian
bootstrap \citep{rubin1981bayesian}, which assigns random probability
weights to the observed predictor records:
\[
W=(W_1,\ldots,W_n)^\top\sim\operatorname{Dirichlet}(1,\ldots,1),\qquad
P=\sum_{i=1}^n W_i\delta_{(A_i,X_i)},
\]
where \(\delta_{(A_i,X_i)}\) denotes a point mass at
\((A_i,X_i)\).
We draw \(f\) and \(W\) independently given the data,
consistent with the posterior factorization under
independent priors for the conditional outcome model
and the predictor distribution.
Let \(\Pi_n(\cdot\mid\mathcal D_n)\) denote the resulting
joint posterior distribution of \((f,P)\).

For a joint posterior draw \((f,P)\), the projection
in \eqref{eq:projection} becomes
\begin{equation}\label{eq:posterior-projection}
q=\argmin_{g\in V}
\sum_{i=1}^n W_i
\{f(A_i,X_i)-g(A_i,X_i)\}^2.
\end{equation}
We calculate the Lipschitz benchmark in \eqref{eq:benchmark}
using the resulting residual \(r=f-q\).
For each observed predictor value \(Z_i=(A_i,X_{c,i})\),
let \(\mathcal J_i=\{j:X_{d,j}=X_{d,i},\ Z_j\ne Z_i\}\)
index the records in the same stratum with predictor values
different from \(Z_i\).
The empirical benchmark for each stratum is the largest
99th percentile of residual change rates across its
observed predictor values:
\begin{equation}\label{eq:posterior-benchmark}
L_{n,r}^{\mathrm{obs}}(x_d)
=\max_{i:X_{d,i}=x_d}
\operatorname{quantile}_{0.99}
\left\{
\frac{|r(A_i,X_i)-r(A_j,X_j)|}
{\norm{Z_i-Z_j}_n}
:j\in\mathcal J_i
\right\},
\end{equation}
where \(\operatorname{quantile}_{0.99}\) denotes the
99th sample percentile over \(j\in\mathcal J_i\), and
\(\norm{\cdot}_n\) is the empirical version of \(\norm{\cdot}_P\)
using sample standard deviations.
Each posterior draw of \(r=f-q\) yields a value of \(L_{n,r}^{\mathrm{obs}}(x_d)\).
For a given summary space \(V\), we set the stratum benchmark to its posterior median under \(\Pi_n(\cdot\mid\mathcal D_n)\),
\begin{equation}\label{eq:posterior-median-benchmark}
\widehat L_V^{\mathrm{obs}}(x_d)
=\operatorname{quantile}_{0.5}\!\left\{L_{n,r}^{\mathrm{obs}}(x_d)\ \middle|\ \mathcal D_n\right\}.
\end{equation}
The posterior median is a natural choice here to provide a fixed reference scale that does not vary across posterior draws.

For observation \(i\), let \(D_i=d(A_i,X_i)\) and \(Z_i^{\mathrm{pol}}=(D_i,X_{c,i})\), and let \((U_{n,i},X_{d,i})\) be its anchor point obtained by projecting \(Z_i^{\mathrm{pol}}\) onto \(\mathcal H_{X_{d,i}}\) under \(\norm{\cdot}_n\).
Under the drawn distribution \(P\), the expectations
in \eqref{eq:bounds} become weighted averages over
the observed records, giving
\begin{equation}\label{eq:posterior-center-radius}
\begin{aligned}
b_n^\pm(f,P)
={}&\sum_{i=1}^{n} W_i
\{f(U_{n,i},X_{d,i})-f(A_i,X_i)\}\\
&+\sum_{i=1}^{n} W_i
\{q(D_i,X_i)-q(U_{n,i},X_{d,i})\}\\
&\pm\Gamma\sum_{i=1}^{n} W_i
\widehat L_V^{\mathrm{obs}}(X_{d,i})
\norm{Z_i^{\mathrm{pol}}-U_{n,i}}_n.
\end{aligned}
\end{equation}

Each posterior draw of \((f,P)\) yields an interval with estimated bounds
\([b_n^-(f,P),\allowbreak b_n^+(f,P)]\) for the policy effect.
The width of each interval reflects uncertainty about
residual changes outside \(\mathcal H\), while variation
in its endpoints across posterior draws reflects estimation
uncertainty in \(f\) and \(P\) given this reference scale and \(\Gamma\). To account for both sources
of uncertainty, we construct an interval that contains
\([b_n^-(f,P),b_n^+(f,P)]\) with posterior probability at least
\(1-\alpha\). For \(0<\alpha<1\), we report
\begin{equation}\label{eq:posterior-interval}
\begin{aligned}
I_{V,1-\alpha}&=[\widehat b^-,\widehat b^+],\\
\widehat b^-&=\operatorname{quantile}_{\alpha/2}
\{b_n^-(f,P)\mid\mathcal D_n\},\\
\widehat b^+&=\operatorname{quantile}_{1-\alpha/2}
\{b_n^+(f,P)\mid\mathcal D_n\},
\end{aligned}
\end{equation}
where the quantiles are taken under \(\Pi_n\).
By the definition of the two posterior quantiles and a union bound,
the resulting interval satisfies
\[
\Pi_n\!\left\{
[b_n^-(f,P),b_n^+(f,P)]\subseteq I_{V,1-\alpha}
\ \middle|\ \mathcal D_n
\right\}\geq1-\alpha.
\]

In practice, we calculate the effect
bounds for each of \(S\) joint posterior draws
\((f^{(s)},P^{(s)})\), \(s=1,\ldots,S\), evaluating \(\widehat L_V^{\mathrm{obs}}(x_d)\) as the sample median of \(L_{n,r^{(s)}}^{\mathrm{obs}}(x_d)\) over the \(S\) draws.
We use the empirical \(\alpha/2\)
quantile of the resulting lower bounds and the empirical
\(1-\alpha/2\) quantile of the resulting upper bounds
as the interval endpoints.

\subsection{Response summary construction and selection}
\label{sec:selection}

A summary $q$ that is misspecified or omits important response features may lead to
a large residual term in \eqref{eq:bounds}.
Including additional terms can reduce this discrepancy and reduce the widths of the bounds,
but their contributions to the policy effect may be
estimated imprecisely, particularly when the policy
assigns treatments beyond the observed support.
Thus, even when the effect bounds are narrow at each
posterior draw, they may be centered around very
different values of the policy effect across posterior draws, leading to a
wide reported interval in \eqref{eq:posterior-interval}.

To construct the summary space \(V\) in
\eqref{eq:projection}, let \(\Psi(a,x)\in\mathbb R^M\)
collect the candidate basis functions from which the
terms of the response summary are selected. Following the principle of parsimonious
posterior summarization \citep{hahn2015decoupling,woody2021model},
we approximate \(f(a,x)\) by \(\Psi(a,x)^\top\beta\)
and add a sparsity-inducing penalty \(J(\beta)\),
such as the adaptive lasso penalty \citep{zou2006adaptive},
to the posterior expected squared approximation error.
For a given penalty weight \(\eta\geq0\), we obtain
the coefficients by solving
\begin{equation}\label{eq:summary-posterior-loss}
\widehat\beta(\eta)\in
\argmin_{\beta\in\mathbb R^M}
\left[
\frac12\E_{\rm post}
\left\{
\int
\{f(a,x)-\Psi(a,x)^\top\beta\}^2
\,\mathrm dP(a,x)
\right\}
+\eta J(\beta)
\right],
\end{equation}
where \(\E_{\rm post}\) denotes expectation under
\(\Pi_n(\cdot\mid\mathcal D_n)\).

Let \(\bar f_i=\E_{\rm post}\{f(A_i,X_i)\}\).
Under the joint posterior in Section~\ref{sec:posterior},
the weights \(W_i\) are independent of \(f\) and satisfy
\(\E_{\rm post}(W_i)=1/n\).
Assuming finite posterior second moments for the
fitted responses, we have
\[
\begin{aligned}
&\E_{\rm post}
\left\{
\int
\{f(a,x)-\Psi(a,x)^\top\beta\}^2
\,\mathrm dP(a,x)
\right\}\\
&\quad=
\frac1n\sum_{i=1}^n
\{\bar f_i-\Psi(A_i,X_i)^\top\beta\}^2\\
&\qquad+
\frac1n\sum_{i=1}^n
\operatorname{Var}_{\rm post}\{f(A_i,X_i)\}.
\end{aligned}
\]
Since the posterior variances do not depend on
\(\beta\), the coefficients in
\eqref{eq:summary-posterior-loss} can be obtained
by penalized least squares on the posterior mean
response:
\begin{equation}\label{eq:summary-path}
\widehat\beta(\eta)\in
\argmin_{\beta\in\mathbb R^M}
\left[
\frac1{2n}\sum_{i=1}^n
\{\bar f_i-\Psi(A_i,X_i)^\top\beta\}^2
+\eta J(\beta)
\right].
\end{equation}
As \(\eta\) increases the model becomes more sparse, and we use the subsets of basis
functions with nonzero coefficients along the solution path for
\(\widehat\beta(\eta)\) to construct a collection
\(\mathcal V_n\) of candidate summary models.
For each candidate model \(V\in\mathcal V_n\), we
construct the summary \(q\) for each joint posterior
draw of \((f,P)\) using the unpenalized projection
in \eqref{eq:posterior-projection}.

For a given policy \(d\) and sensitivity parameter
\(\Gamma\), we calculate the corresponding effect bounds
\(b_{V,d}^-\) and \(b_{V,d}^+\) in
\eqref{eq:posterior-center-radius} for each candidate model. Our goal now is to select a single model among this class of potential summaries contained in $\mathcal V_n$.
To compare summaries on a common scale, we consider
how much error a point estimate of the policy effect
could incur given these bounds.
For a possible estimate \(t\) of the policy effect
\(\tau\), the largest squared error over the interval
at a given posterior draw is
\begin{equation}\label{eq:selection-loss}
\begin{aligned}
\mathcal L_{V,d}(t)
&=\sup_{u\in[b_{V,d}^-,b_{V,d}^+]}(u-t)^2\\
&=\max\{(b_{V,d}^--t)^2,(b_{V,d}^+-t)^2\}.
\end{aligned}
\end{equation}
For each summary, we define the evaluation criterion
\(Q_d(V)\) as the square root of the smallest posterior
expected loss attainable with a single estimate \(t\):
\[
Q_d(V)=
\left[
\min_{t\in\mathbb R}
\E_{\rm post}\{\mathcal L_{V,d}(t)\}
\right]^{1/2}.
\]
We assume finite posterior second moments for the
bounds.

To interpret this criterion, let
\[
C_{V,d}=\frac{b_{V,d}^++b_{V,d}^-}{2},
\qquad
R_{V,d}=\frac{b_{V,d}^+-b_{V,d}^-}{2},
\]
where \(C_{V,d}\) denotes the sum of the first two terms
in \eqref{eq:posterior-center-radius} and \(R_{V,d}\)
denotes the bound on the residual contribution given by the last term in \eqref{eq:posterior-center-radius}.
The loss in \eqref{eq:selection-loss} becomes
\[
\mathcal L_{V,d}(t)
=\{|C_{V,d}-t|+R_{V,d}\}^2.
\]
The criterion \(Q_d(V)\) thus favors summaries that
yield narrow effect bounds centered around similar
values across posterior draws.
If the effect bounds were known, the minimum would be
attained at \(t=C_{V,d}\), giving \(Q_d(V)=R_{V,d}\).
If the residual bound has width zero for all posterior draws,
\(Q_d(V)=\{\operatorname{Var}_{\rm post}(C_{V,d})\}^{1/2}\),
the posterior standard deviation of the center of the
effect bounds.

Spurious response patterns that are negligible within
the observed support can be amplified when extrapolated.
We therefore favor simpler summaries when additional
terms offer little reduction in \(Q_d(V)\).
Define \(Q_{\min}=\min_{V\in\mathcal V_n}Q_d(V)\).
For a prespecified relative tolerance \(\epsilon\in[0,1)\),
we select the space \(\widehat V\) of smallest dimension
among the candidates in \(\mathcal V_n\) satisfying
\begin{equation}\label{eq:near-best}
(1-\epsilon)Q_d(V)\leq Q_{\min}.
\end{equation}
The tolerance \(\epsilon\) limits the proportional
reduction in \(Q_d(\widehat V)\) attainable by choosing
the candidate with the smallest criterion value. This is similar in nature to the 1-SD rule when selecting tuning parameters for sparse regression models in that it aims to find more parsimonious models with relatively similar performance. 

We now illustrate candidate summary spaces using polynomial
response summaries. Let \(\Psi(a,x)\) collect all monomials in
\((a,x_c)\) up to a chosen total degree, using the
stratum-specific basis construction in
Section~\ref{sec:polynomial}. Table~\ref{tab:polynomials} gives
examples up to degree three, illustrating how quadratic and
cubic terms add curvature, interactions among treatments, and
effect modification to an affine summary. Full details on
constructing the polynomial candidate spaces are given in
Appendix~\ref{app:selection}.

\begin{table}[!htbp]
\setlength{\belowcaptionskip}{6pt}
\centering\small
\caption{Examples of polynomial response summaries \(q(a,x)\) up to
degree three for two treatments \((a_1,a_2)\) and one continuous
covariate \(x\).}
\label{tab:polynomials}
\renewcommand{\arraystretch}{1.25}
\begin{tabular}{ll}
\toprule
Highest degree & Example of \(q(a,x)\) \\
\midrule
Linear    & \(\theta_{1}+\theta_{2}a_1+\theta_{3}a_2+\theta_{4}x\) \\
Quadratic & \(\theta_{1}+\theta_{2}a_1+\theta_{3}a_2+\theta_{4}x+\theta_{5}a_1^2+\theta_{6}a_1a_2+\theta_{7}a_1x\) \\
Cubic     & \(\theta_{1}+\theta_{2}a_1+\theta_{3}a_2+\theta_{4}x+\theta_{5}a_1^2+\theta_{6}a_1a_2+\theta_{7}a_1x+\theta_{8}a_1^3+\theta_{9}a_1^2x\) \\
\bottomrule
\end{tabular}
\end{table}
\FloatBarrier

\subsection{Large-sample properties}\label{sec:theory}

In this section we show that the policy-effect bounds
in \eqref{eq:bounds} can be estimated consistently from
the observed data. Let \(f_0\) and \(P_0\) be the true mean response and
predictor distribution, and let \(\Pr_0\) denote probability under the true data-generating distribution.
Suppose that \(\mathcal V_n\subseteq\mathcal V\), where
\(\mathcal V\) is a fixed finite family of summary spaces.
For a fixed policy \(d\), region \(\mathcal H\),
sensitivity parameter \(\Gamma\geq0\), and
\(\alpha\in(0,1)\), let \(b_V^\pm\) denote the
population effect bounds in \eqref{eq:bounds} with the
calibration in \eqref{eq:calibration} for each
\(V\in\mathcal V\), and let \(\widehat b_V^\pm\)
denote the corresponding interval endpoints in
\eqref{eq:posterior-interval}.

\begin{theorem}[Consistency of the benchmark and interval endpoints]
\label{thm:consistency}
Suppose the regression posterior is uniformly consistent
on the observed support, that is, for every \(\varepsilon>0\),
\begin{equation}\label{eq:reg-consistency}
\Pi_n\left(
\sup_{(a,x)\in\mathcal S}|f(a,x)-f_0(a,x)|>\varepsilon
\ \middle|\ \mathcal D_n
\right)\longrightarrow0
\end{equation}
in probability. Assume also that the remaining
regularity conditions in Appendix~\ref{app:theory} hold for
every \(V\in\mathcal V\). Then for each \(V\in\mathcal V\)
and stratum \(x_d\), the empirical benchmark in
\eqref{eq:posterior-benchmark} satisfies, for every
\(\varepsilon>0\),
\[
\Pi_n\left(
\left|L_{n,r}^{\mathrm{obs}}(x_d)-L_{r_V}^{\mathrm{obs}}(x_d)\right|
>\varepsilon\ \middle|\ \mathcal D_n
\right)\longrightarrow0
\]
in probability, and the posterior-median benchmark in \eqref{eq:posterior-median-benchmark} satisfies \(\widehat L_V^{\mathrm{obs}}(x_d)\longrightarrow L_{r_V}^{\mathrm{obs}}(x_d)\) in probability, where \(L_{r_V}^{\mathrm{obs}}(x_d)\)
is the benchmark in \eqref{eq:benchmark} evaluated under \(P_0\),
with \(r_V\) denoting the residual obtained by projecting
\(f_0\) onto \(V\) under \(P_0\). Furthermore,
\begin{equation}\label{eq:consistency}
\max_{V\in\mathcal V}\max_{\star\in\{-,+\}}
\big|\widehat b_V^\star-b_V^\star\big|
\longrightarrow0
\quad\text{in probability}.
\end{equation}
\end{theorem}

For the summary space \(\widehat V\) selected by
\eqref{eq:near-best}, the uniform convergence in
\eqref{eq:consistency} implies
\[
\max_{\star\in\{-,+\}}
\left|\widehat b_{\widehat V}^{\star}
-b_{\widehat V}^{\star}\right|
\longrightarrow0\quad\text{in probability}.
\]
Thus, consistency of the interval endpoints is preserved
even when the selected summary space varies with the data
and sample size. Lastly, Corollary~\ref{cor:coverage} shows the implication of this result for the asymptotic coverage of our procedure.

\begin{corollary}[Asymptotic coverage]
\label{cor:coverage}
Suppose the conditions of Theorem~\ref{thm:consistency}
hold. For each \(V\in\mathcal V\), assume that
the true residual function \(r_V\) satisfies
Assumption~\ref{ass:residual} under the calibration
in \eqref{eq:calibration}, with strict inequality
in \eqref{eq:lipschitz} between \((D,X)\) and its anchor point \((U,X_d)\) under \(P_0\)
on a set of positive probability.
Then
\[
\Pr_0\{\tau\in I_{\widehat V,1-\alpha}\}
\longrightarrow 1.
\]
\end{corollary}

When the stratum supports are convex and \(\mathcal H=\mathcal S\), these results also hold using empirical convex hulls of the observed predictors within each stratum (Appendix~\ref{app:endpoint}).

\section{Simulation studies}\label{sec:simulation}

We examine how summary-guided extrapolation performs under different response structures and increasingly large policy shifts.
In practice, candidate basis functions for response summaries can be chosen to reflect plausible response patterns, but the form of the true response is unknown.
Using the polynomial implementation in Section~\ref{sec:selection} with total degree at most three, we therefore use the same set of candidate basis functions (see Table~\ref{tab:polynomials} for examples) across three settings: a linear response, a response with nonpolynomial effect modification, and an exponential response.
Each uses five treatments, 500 independent datasets of 1,000 observations, and \(Y=f(A,X)+\varepsilon\), where \(\varepsilon\sim N(0,0.25^2)\).
Let \(A^{[j]}\) and \(D^{[j]}\) denote the \(j\)th components of
\(A\) and \(D\), respectively.
The six predictors \((A^{[1]},\ldots,A^{[5]},X)\) are drawn jointly from a Gaussian copula with common pairwise correlation \(\rho=0.5\) and \(\operatorname{Unif}[0,1]\) marginal distributions, independent of \(\varepsilon\). We consider four policy shift sizes, given by \(\delta\in\{0.25,0.50,0.75,1.00\}\). The three data generating processes are summarized below.

\paragraph{Case 1: Linear response.}
Here
\[
f(a,x)=\sum_{j=1}^5a_j+x,\qquad
D^{[j]}=A^{[j]}+\delta\quad(j=1,\ldots,5),\qquad
\tau(\delta)=5\delta.
\]
The linear response belongs to every candidate summary model we use,
though the policy values for all five exposures can fall outside
their observed ranges.

\paragraph{Case 2: Effect modification.}
Here
\[
f(a,x)=\sum_{j=1}^5a_j+x+\frac{1}{1+\exp\{-8(a_1-0.2-0.8x)\}},\qquad
D^{[j]}=A^{[j]}+\delta\quad(j=1,\ldots,5).
\]
The logistic term represents a bounded dose--response component in \(a_1\) shifted by \(x\), increasing and leveling off toward a finite upper limit. This introduces nonpolynomial effect modification, so no candidate summary model contains the true response.

\paragraph{Case 3: Exponential response.}
Here
\[
f(a,x)=\exp\!\left\{0.2\left(\sum_{j=1}^5a_j+x\right)\right\},\qquad
D^{[j]}=A^{[j]}+\delta\quad(j=1,\ldots,5).
\]
A polynomial summary may approximate the exponential response well within the observed support but fail to capture its more rapid growth at the higher exposure levels assigned by the policy. This setting examines how well a residual bound calibrated on observed residual changes accommodates the resulting extrapolation error as the policy shift increases.

\subsection{Methods and evaluation}
We compare the proposed summary-guided extrapolation method with direct SoftBART posterior intervals that do not account for violations of positivity, as well as a full-response Lipschitz method based on \citet{koo2026causal}. The latter maps unsupported joint policy predictors \(Z^{\mathrm{pol}}=(D,X_c)\) to supported predictor values \(\widetilde Z\) and bounds the difference in mean response between the original and mapped assignments using a Lipschitz condition on \(f\):
\[
|f(Z^{\mathrm{pol}},X_d)-f(\widetilde Z,X_d)|
\leq \Gamma L_f(X_d)\norm{Z^{\mathrm{pol}}-\widetilde Z}_P,
\]
where \(L_f(X_d)\) is calibrated using rates of change in the fitted response at observed predictor values. All three methods use the same SoftBART specification to estimate the mean response \(f\).

For summary-guided extrapolation, we define \(\mathcal H\) using empirical convex hulls of the observed predictors and project the joint policy predictors onto \(\mathcal H\) to construct intervals as in \eqref{eq:posterior-center-radius}--\eqref{eq:posterior-interval}. We evaluate \(\Gamma\in\{1,0.5\}\) and select a response summary separately for each policy shift and value of \(\Gamma\) using the selection rule in \eqref{eq:near-best} with \(\epsilon=0.03\). All reported intervals use \(\alpha=0.05\). Implementation details and complete numerical results are given in Appendix~\ref{app:comparators}. Figure~\ref{fig:coverage-width} reports empirical coverage of the true policy effect and mean interval width at each shift.

\begin{figure}[p]
\centering
\IfFileExists{coverage_width.pdf}{%
  \includegraphics[width=\textwidth]{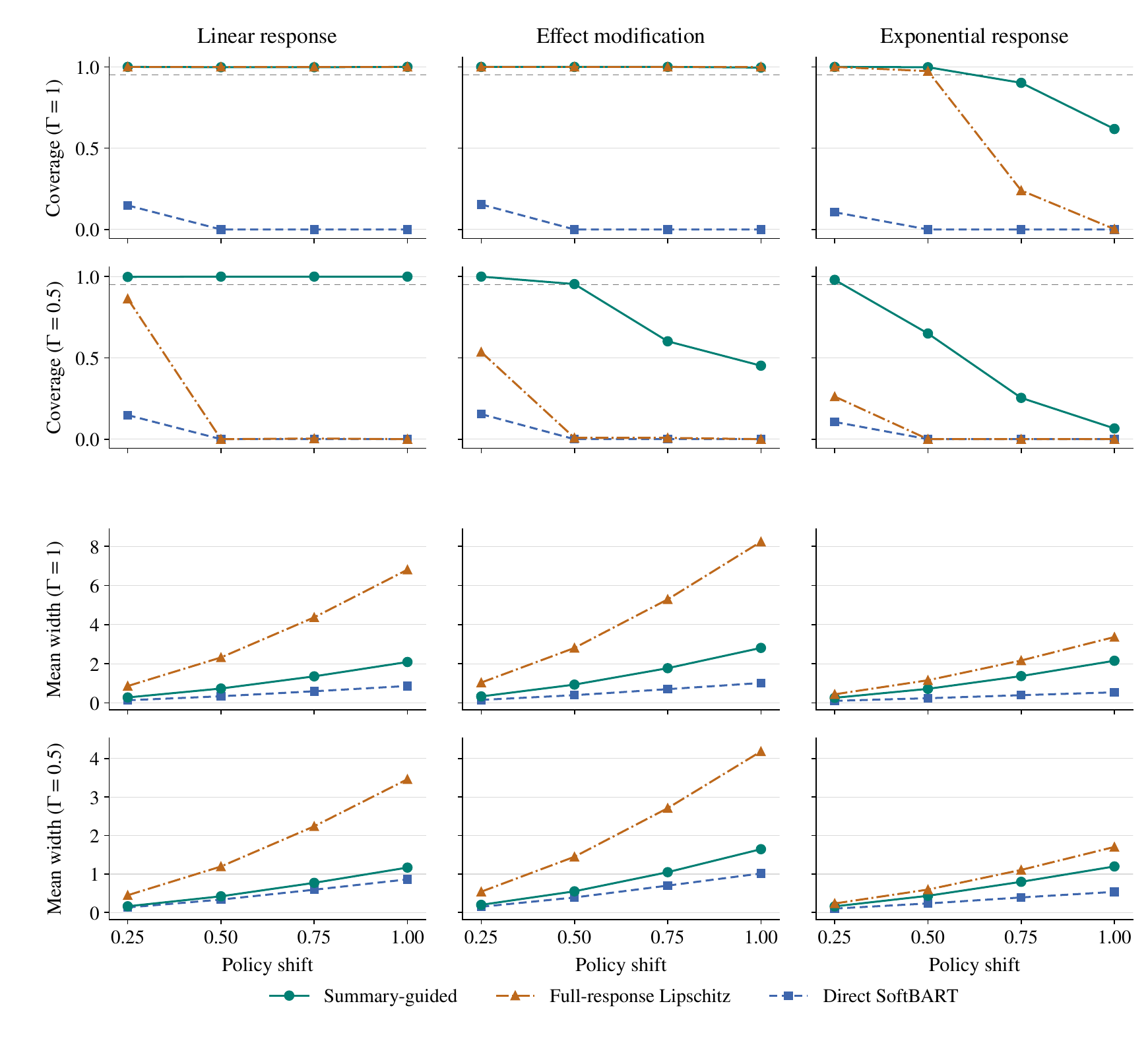}%
}{%
  \rule{0pt}{0.85\textwidth}%
}
\caption{Policy-effect coverage and mean interval width over 500 datasets per setting at \(\Gamma=1\) and \(\Gamma=0.5\) for the summary-guided, full-response Lipschitz, and direct SoftBART methods. The dashed horizontal line marks 95\% coverage.}\label{fig:coverage-width}
\end{figure}

\subsection{Results}
Direct SoftBART intervals rarely covered the true policy effect.
In the linear setting, SoftBART failed to sustain the linear
increase in response beyond the observed range, despite a
mean RMSE of only 0.042 at observed predictors.
At the largest shift, the average direct SoftBART estimate
was 61\% of the true policy effect.

In the linear and effect-modification settings at \(\Gamma=1\), both
summary-guided and full-response Lipschitz intervals achieved at
least 99.6\% empirical coverage at every shift.
At the largest shift, the summary-guided intervals were only 31\% and
34\% as wide on average as the full-response Lipschitz intervals in
the linear and effect-modification settings, respectively, and
excluded zero in every dataset, whereas the full-response Lipschitz
intervals all included zero.
At \(\Gamma=0.5\), full-response Lipschitz coverage collapsed to at
most 0.8\% for \(\delta\geq0.50\) in both settings, whereas
summary-guided extrapolation retained 99.8\%--100.0\% coverage in
the linear setting with nearly halved interval widths and degraded gradually
in the effect-modification setting (from 100.0\% to 45.2\%).

In the exponential setting, summary-guided extrapolation achieved
higher coverage than the full-response Lipschitz method with
narrower intervals at both \(\Gamma=1\) and \(\Gamma=0.5\).
At \(\Gamma=1\), summary-guided coverage stayed near 100\% at the
two smaller shifts and declined to 90.2\% at \(\delta=0.75\) and
61.8\% at \(\delta=1.00\) (compared with 24.0\% and 0.2\% for
full-response Lipschitz), with a sharper decline at \(\Gamma=0.5\)
(falling to 6.6\% at \(\delta=1.00\), while full-response Lipschitz
dropped to 0.0\% for \(\delta\geq0.50\)).
The summary underestimated the growth of the response beyond the
observed range, and the residual bound calibrated on observed
residual changes was insufficient to compensate for this
underestimation.

\FloatBarrier

\section{Application to fine particulate matter mixtures}\label{sec:application}
\subsection{Data, designs, and methods}\label{sec:app-methods}
We analyze $n=3{,}109$ U.S.\ counties in 2019 to examine county-level policy effects on stroke hospitalizations under proportional reductions in fine particulate matter ($\mathrm{PM}_{2.5}$) chemical components, following the data framework of \citet{huang2026multivariate}.
The five exposures $A$ are annual 2019 concentrations ($\mu\mathrm{g}/\mathrm{m}^3$) of black carbon ($\mathrm{BC}$), ammonium ($\mathrm{NH}_4$), nitrate ($\mathrm{NO}_3$), organic matter ($\mathrm{OM}$), and sulfate ($\mathrm{SO}_4$) from the Atmospheric Composition Analysis Group \citep{van2024north}.
The discrete covariate $X_d$ indicates the four U.S.\ Census regions (Northeast, Midwest, South, and West), and the continuous covariates $X_c$ are county-level poverty rate, unemployment rate, adult smoking prevalence, and proportion of Black residents from the U.S.\ Census Bureau American Community Survey and Centers for Disease Control and Prevention (CDC) surveillance systems.
The outcome $Y$ is the 2019 age-standardized stroke hospitalization rate per 1,000 Medicare beneficiaries aged 65 and older from the CDC Interactive Atlas of Heart Disease and Stroke, with a sample mean of $11.84$.
Policy effects are interpreted under conditional mean exchangeability given $X=(X_c,X_d)$, recognizing that county-level observational data remain subject to potential unmeasured confounding.

Our primary analysis estimates policy effects under modified
treatment policies corresponding to proportional exposure
reductions of $5\%, 10\%, \ldots, 50\%$. Reductions are applied
either jointly to all five $\mathrm{PM}_{2.5}$ components or to
$\mathrm{SO}_4$ alone while holding the other four components at
their observed levels. Because potential outcomes under
hypothetical pollution reductions are unobserved, we also conduct
a secondary holdout analysis in which we exclude high- or
low-exposure counties from model fitting, construct 95\%
intervals for the average mean response over the held-out
counties, and compare them with the observed held-out mean.
First, we hold out the highest third of counties ($1{,}037$ counties) for each of the five $\mathrm{PM}_{2.5}$ components in turn and fit the models on the remaining two-thirds of the data ($2{,}072$ counties).
Second, we fix the lowest $20\%$ of counties in terms of $\mathrm{BC}$ levels ($622$ counties) as the held-out group and fit the models only to counties above the $20$th, $25$th, $30$th, $35$th, or $40$th percentile of $\mathrm{BC}$, omitting intermediate counties from training.

We compare summary-guided extrapolation with direct SoftBART posterior intervals and a full-response Lipschitz method based on \citet{koo2026causal}, all using the SoftBART specification in Appendix~\ref{app:comparators}.
For summary-guided extrapolation, $\mathcal H_{x_d}$ is the convex hull of the nine-dimensional continuous predictors $Z=(A,X_c)$ within region $x_d$, constructed from the observed counties in the policy analysis and from the training counties in each holdout split.
Using the polynomial construction in Section~\ref{sec:selection}, we form candidate summary spaces from polynomials of total degree at most two in $Z$ within each region. For the primary policy analysis, we construct policy-effect intervals as in \eqref{eq:posterior-center-radius}. The same approach applies directly to average mean responses as well, giving the corresponding extrapolation intervals for the holdout analysis (see Appendix~\ref{app:application}).
We set $\Gamma=1$ in the main analysis, select a response summary separately for each policy or holdout split using \eqref{eq:near-best} with $\epsilon=0.03$, and report 95\% intervals ($\alpha=0.05$).
Cohort statistics, comparator details, and additional results, including $\Gamma=2$, appear in Appendix~\ref{app:application}.

\subsection{Policy-effect results}
\begin{figure}[!htbp]
\centering
\IfFileExists{application_policy.pdf}{%
  \includegraphics[width=\textwidth]{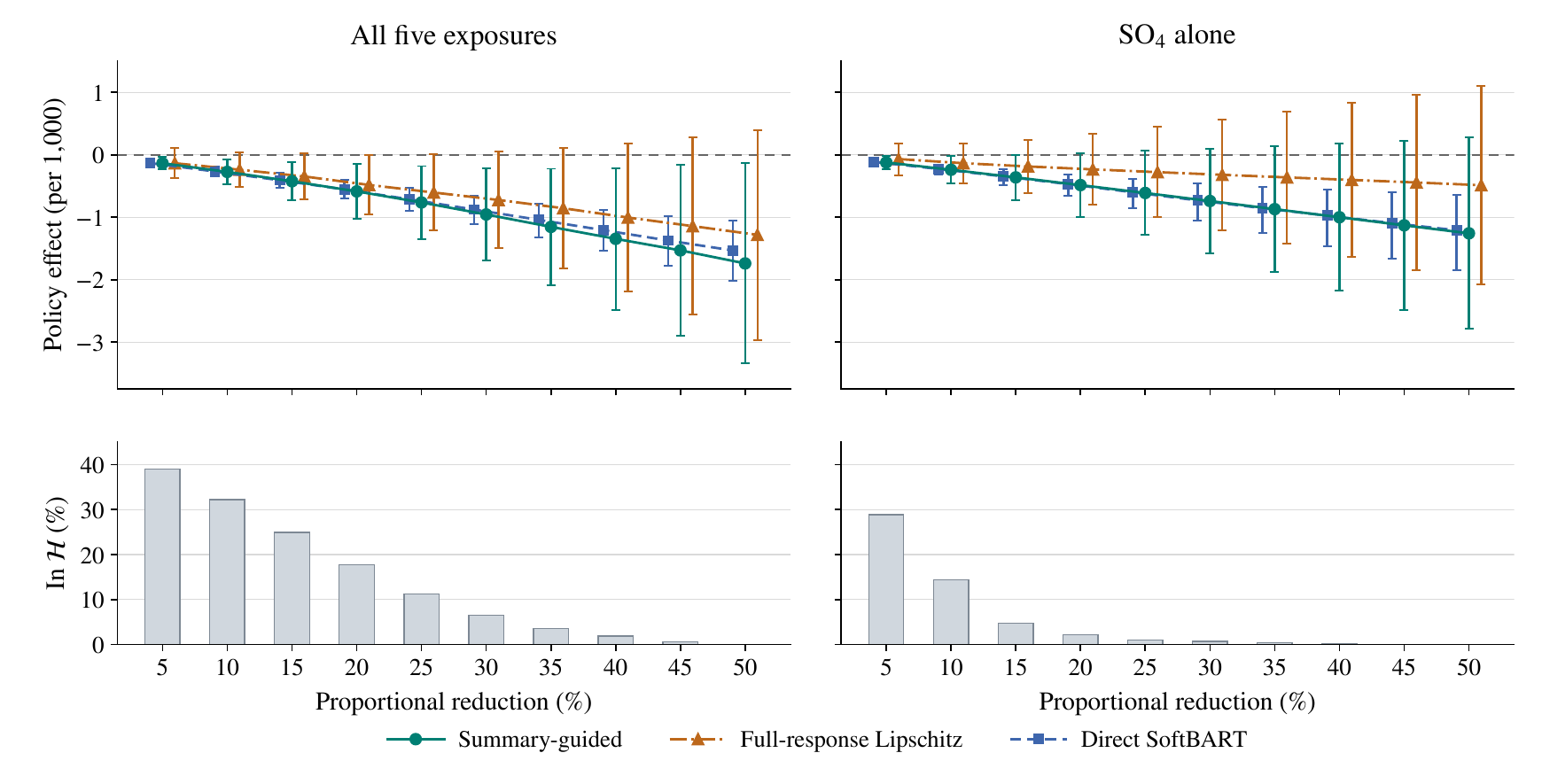}%
}{%
  \rule{0pt}{0.50\textwidth}%
}
\caption{County-level 95\% policy-effect intervals at $\Gamma=1$ (top) and percentage of counties whose policy-assigned predictor values $(D_i,X_i)$ remain in $\mathcal H$ (bottom), under proportional reductions of all five exposures (left) and $\mathrm{SO}_4$ alone (right). In the top panels, vertical bars show 95\% intervals; plotted symbols mark posterior mean effects for direct SoftBART and interval centers for the summary-guided and full-response Lipschitz methods.}\label{fig:app-policy}
\end{figure}

As the proportional reduction in the exposures increases, most policy-assigned predictor values $(D_i,X_i)$ fall outside the within-region convex hulls $\mathcal H$ (Figure~\ref{fig:app-policy}, bottom), leaving $17.8\%$ in $\mathcal H$ at a $20\%$ joint reduction and none at $50\%$.
Reducing $\mathrm{SO}_4$ alone moves policy assignments outside $\mathcal H$ even faster, leaving only $2.2\%$ in $\mathcal H$ at a $20\%$ reduction because the other positively correlated components are held fixed.

Direct SoftBART indicates reductions in stroke hospitalizations with narrow intervals across both sets of policies (Figure~\ref{fig:app-policy}, top), even at large shifts where no policy assignments remain in $\mathcal H$.
Summary-guided extrapolation yields narrower intervals than the full-response Lipschitz method across every policy.
Under joint reductions of all five components, summary-guided intervals remain below zero throughout, indicating a significant effect on stroke hospitalization rates, whereas full-response Lipschitz intervals include zero for nearly every policy.
Under $\mathrm{SO}_4$-only reductions, summary-guided intervals exclude zero only at small shifts ($5\%$ and $10\%$), reflecting the limited information in the data for large single-component reductions when co-varying components are held fixed.
Moreover, by data-adaptively selecting a parsimonious quadratic summary for each policy, the selection rule in \eqref{eq:near-best} produces intervals about $10\%$ narrower across all 20 policies than an affine summary that fits only linear main effects, while choosing simpler quadratic summaries with fewer higher-order terms at larger reductions (Appendix~\ref{app:application}).

\subsection{Holdout validation results}\label{sec:app-holdout}
\begin{table}[!htbp]
\setlength{\belowcaptionskip}{6pt}
\centering\footnotesize\setlength{\tabcolsep}{1.75pt}
\caption{Holdout validation 95\% intervals and interval widths (stroke hospitalizations per 1,000 Medicare beneficiaries, $\Gamma=1$) across ten holdout splits in 2019. No.\ of training counties is the number of counties used to fit the models in each split, mean distance is the average distance from the held-out counties to their within-region training convex hull $\mathcal H$ standardized by the training-sample coordinate standard deviations, and observed mean is the average stroke hospitalization rate across the held-out counties.}
\label{tab:app-holdout}
\begin{tabular}{@{}lccr@{\hspace{5.2pt}}cr@{\hspace{5.2pt}}cr@{\hspace{5.2pt}}cr@{}}
\toprule
 & {\setstretch{1.05}\begin{tabular}[b]{@{}c@{}}No.\ of\\training\end{tabular}} & Mean & Observed & \multicolumn{2}{c@{\hspace{5.2pt}}}{Direct SoftBART} & \multicolumn{2}{c@{\hspace{5.2pt}}}{Summary-guided} & \multicolumn{2}{c@{}}{Full-response Lipschitz} \\
\cmidrule(r{5.2pt}){5-6}\cmidrule(r{5.2pt}){7-8}\cmidrule{9-10}
Holdout split & counties & distance & mean & Interval & Width & Interval & Width & Interval & Width \\
\midrule
\multicolumn{10}{@{}l}{Highest-third component holdouts ($1{,}037$ held-out counties)} \\
\hspace{0.35em}$\mathrm{BC}$ & 2,072 & 1.63 & 13.11 & [12.99,13.58] & 0.59 & [11.20,16.04] & 4.84 & [9.51,17.06] & 7.55 \\
\hspace{0.35em}$\mathrm{NH}_4$ & 2,072 & 1.06 & 12.50 & [12.89,13.55] & 0.66 & [11.63,15.59] & 3.96 & [9.93,16.06] & 6.13 \\
\hspace{0.35em}$\mathrm{NO}_3$ & 2,072 & 2.47 & 11.41 & [11.64,12.61] & 0.97 & [7.92,16.19] & 8.26 & [5.81,18.42] & 12.61 \\
\hspace{0.35em}$\mathrm{OM}$ & 2,072 & 2.67 & 13.01 & [12.28,12.91] & 0.64 & [9.72,15.75] & 6.03 & [8.08,17.35] & 9.27 \\
\hspace{0.35em}$\mathrm{SO}_4$ & 2,072 & 1.05 & 13.66 & [12.96,14.05] & 1.08 & [12.17,16.39] & 4.22 & [10.72,16.30] & 5.58 \\
\addlinespace
\multicolumn{10}{@{}l}{Lowest-$20\%$ $\mathrm{BC}$ holdouts ($622$ held-out counties)} \\
\hspace{0.35em}Train $>20\%$ & 2,487 & 0.67 & 9.69 & [9.66,10.48] & 0.82 & [8.89,11.54] & 2.65 & [8.49,12.33] & 3.84 \\
\hspace{0.35em}Train $>25\%$ & 2,331 & 0.97 & 9.69 & [9.59,10.50] & 0.91 & [8.37,12.07] & 3.70 & [7.85,13.20] & 5.35 \\
\hspace{0.35em}Train $>30\%$ & 2,176 & 1.36 & 9.69 & [9.54,10.70] & 1.16 & [7.63,12.76] & 5.13 & [7.18,14.43] & 7.25 \\
\hspace{0.35em}Train $>35\%$ & 2,021 & 1.79 & 9.69 & [9.81,11.11] & 1.29 & [7.56,13.55] & 5.99 & [6.96,15.41] & 8.45 \\
\hspace{0.35em}Train $>40\%$ & 1,865 & 2.02 & 9.69 & [10.10,11.28] & 1.18 & [7.83,13.69] & 5.85 & [7.13,15.36] & 8.23 \\
\bottomrule
\end{tabular}
\end{table}

Across all five highest-third component holdouts, every held-out county lies outside its within-region training convex hull (Table~\ref{tab:app-holdout}).
Direct SoftBART produces tight intervals that miss the observed held-out mean in three of the five components, over-predicting in the $\mathrm{NH}_4$ and $\mathrm{NO}_3$ holdouts and under-predicting in the $\mathrm{OM}$ holdout.
Both summary-guided extrapolation and full-response Lipschitz cover the observed held-out mean in all five holdouts, while the summary-guided intervals are 24\% to 36\% narrower.

On the fixed lowest-$20\%$ $\mathrm{BC}$ held-out group, progressively raising the training lower-percentile cutoff increases the mean distance to the within-region training hulls from $0.67$ to $2.02$ while evaluating the same target counties.
Direct SoftBART covers the observed held-out mean when training counties extend down to the $20$th, $25$th, or $30$th percentile, but its over-prediction grows as lower-$\mathrm{BC}$ counties are removed from training, missing the observed mean once training support is restricted above the $35$th and $40$th percentiles.
Both summary-guided extrapolation and full-response Lipschitz cover the observed held-out mean at every cutoff, while the summary-guided intervals widen as training support recedes and remain 29\% to 31\% narrower than the full-response Lipschitz intervals throughout.

\section{Discussion}
In this paper, we developed summary-guided extrapolation to evaluate modified treatment policies for multiple continuous exposures in the presence of positivity violations. By projecting posterior draws of a flexible regression model onto a parsimonious response summary, the method uses the main exposure--response trend learned on the observed support to guide continuation outside \(\mathcal H\), while bounding unmodeled residual deviations through an observed-support Lipschitz sensitivity parameter \(\Gamma\). Selecting a parsimonious summary space based on combined estimation and extrapolation uncertainty balances approximation accuracy against exterior variance, yielding consistent interval endpoints and asymptotic coverage under residual smoothness conditions. Across our simulation studies and the national \(\mathrm{PM}_{2.5}\) mixture analysis, anchoring extrapolation around a learned trend avoided the bias of default tree-ensemble predictions while producing substantially narrower intervals than bounds placed directly on the full response surface.

As with any approach to inference beyond the observed support, the validity of the resulting intervals relies on assumptions that cannot be verified from the observed data alone. In our framework, coverage requires that residual variations outside \(\mathcal H\) do not exceed \(\Gamma\) times their observed-support benchmark. As our exponential simulation study illustrates, when the true response accelerates sharply beyond the observed support in ways not captured by the candidate basis, bounds calibrated at \(\Gamma=1\) can under-cover at large policy shifts. In practice, candidate basis functions should therefore reflect substantive knowledge of plausible exposure--response shapes. Two implementation features also merit attention. First, although we use SoftBART for the initial regression fit, the posterior-summarization construction applies directly to other Bayesian nonparametric models, provided the first-stage model is well calibrated on the observed support. Second, while consistency extends to empirical convex hulls when the stratum supports are convex, in practice these hulls can become sparse as predictor dimension increases.

Several extensions of this work warrant future study. One promising direction is to combine the summary-guided decomposition with additional structural restrictions to obtain tighter bounds when such restrictions are supported by domain knowledge. A second direction concerns the characterization of the support region $\mathcal{H}$. Future work could formally account for uncertainty in estimating this region and explore alternative support definitions that accommodate non-convex geometries. A related but distinct challenge is computational scalability, as constructing convex hulls becomes increasingly difficult as the dimension of the exposure or covariate space increases. One potential avenue for addressing this challenge is to leverage lower-dimensional summaries, such as generalized propensity scores \citep{imai2004causal}, to characterize regions of adequate positivity without explicitly constructing high-dimensional convex hulls. Finally, extending the proposed framework to longitudinal modified treatment policies or time-to-event outcomes would further broaden its applicability in environmental epidemiology and observational causal inference.

\FloatBarrier

\bibliographystyle{abbrvnat}
\bibliography{reference}

\clearpage
\appendix
\section{Proofs and regularity conditions}\label{app:theory}

\subsection{Preservation of represented trends}\label{app:projection}

We verify the property noted at the end of Section~\ref{sec:benchmark}: for a given summary space \(V\), adding any response trend \(h\in V\) to the mean response \(f\) shifts both policy-effect bounds \(b^-\) and \(b^+\) in \eqref{eq:bounds} by the policy effect of \(h\), \(\E\{h(D,X)-h(A,X)\}\), without changing the bound width \(b^+-b^-\).

Let \(q\) be the summary of \(f\) in \eqref{eq:projection}, with residual \(r=f-q\).
Since \(V\) is a linear space and \(h\in V\),
both \(q+h\) and \(g-h\) belong to \(V\) for any \(g\in V\).
Optimality of \(q\) gives
\[
\begin{aligned}
\E_P[\{(f+h)(A,X)-g(A,X)\}^2]
&=\E_P[\{f(A,X)-(g-h)(A,X)\}^2]\\
&\geq \E_P[\{f(A,X)-q(A,X)\}^2].
\end{aligned}
\]
Equality is attained at \(g=q+h\), so the summary
of \(f+h\) is \(q+h\).
The residual response remains
\[
(f+h)(a,x)-(q+h)(a,x)=r(a,x).
\]
Under the calibration in \eqref{eq:calibration},
the third term in \eqref{eq:bounds} depends on \(f\)
only through \(r\). Hence the bound width
\(b^+-b^-\) is unchanged.

By \eqref{eq:bounds}, each policy-effect bound
therefore shifts by
\[
\begin{aligned}
&\E\{h(U,X_d)-h(A,X)\}\\
&\quad+\E\{h(D,X)-h(U,X_d)\}\\
&=\E\{h(D,X)-h(A,X)\}.
\end{aligned}
\]

\subsection{Regularity conditions}\label{app:regularity}
Recall from Sections~\ref{sec:summary} and \ref{sec:theory} that \(f_0\) and \(P_0\) denote the true mean response and predictor distribution, with observed support \(\mathcal S=\operatorname{supp}(A,X)\).
For each stratum \(x_d\), let \(P_{x_d}\) denote the conditional distribution of \(Z=(A,X_c)\) given \(X_d=x_d\) under \(P_0\), with support \(\mathcal S_{x_d}\).
Theorem~\ref{thm:consistency} uses the following regularity conditions, where \(r_V\) denotes the residual from projecting \(f_0\) onto \(V\) under \(P_0\).
\begin{enumerate}
\item There are finitely many strata, each with \(P_0(X_d=x_d)>0\). For each stratum \(x_d\), each coordinate of \(Z\) has a bounded density under \(P_{x_d}\), and \(f_0(\cdot,x_d)\) is Lipschitz on \(\mathcal S_{x_d}\).
\item For each \(V\in\mathcal V\) and stratum \(x_d\), with \(Z'\sim P_{x_d}\) and benchmark quantile level \(p=0.99\),
\begin{equation}\label{eq:quantile-stability}
\begin{aligned}
\lim_{\xi\downarrow0}\sup_{z\in\mathcal S_{x_d}}
\Bigg[
&\operatorname{quantile}_{p+\xi}\!
\left\{\frac{|r_V(z,x_d)-r_V(Z',x_d)|}{\norm{z-Z'}_{P_0}}\right\}\\
&\quad-\operatorname{quantile}_{p-\xi}\!
\left\{\frac{|r_V(z,x_d)-r_V(Z',x_d)|}{\norm{z-Z'}_{P_0}}\right\}
\Bigg]=0.
\end{aligned}
\end{equation}
\item The observed support \(\mathcal S\) and policy support \(\operatorname{supp}(D,X)\) lie in a common compact set. Each coordinate of \(Z\) has a positive, finite variance under \(P_0\).
\item Each space \(V\in\mathcal V\) has a fixed finite basis \(\Phi\) whose components are bounded on \(\mathcal S\cup\operatorname{supp}(D,X)\) and Lipschitz on each \(\mathcal S_{x_d}\), with positive-definite Gram matrix \(\E_0\{\Phi(A,X)\Phi(A,X)^\top\}\).
\end{enumerate}

\subsection{Consistency and asymptotic coverage}\label{app:endpoint}
\begin{proof}[Proof of Theorem~\ref{thm:consistency}]
For a given \(V\in\mathcal V\), let \(q_V(a,x)=\Phi(a,x)^\top\theta_V\) denote the population summary in \eqref{eq:projection} evaluated at \((f_0,P_0)\), so that \(r_V=f_0-q_V\).
Since the Gram matrix \(G=\E_0\{\Phi(A,X)\Phi(A,X)^\top\}\) is positive definite, \(\theta_V\) is uniquely determined by the normal equations for \eqref{eq:projection},
\begin{equation}\label{eq:pop-normal}
G\theta_V=\E_0\{\Phi(A,X)f_0(A,X)\}.
\end{equation}

Let \((f^{(s)},P^{(s)})\) denote a generic draw from the joint posterior \(\Pi_n(\cdot\mid\mathcal D_n)\) in Section~\ref{sec:posterior}, where \(P^{(s)}=\sum_{i=1}^n W_i^{(s)}\delta_{(A_i,X_i)}\) has Bayesian-bootstrap weights \(W^{(s)}=(W_1^{(s)},\ldots,W_n^{(s)})^\top\) drawn independently of \(f^{(s)}\) given \(\mathcal D_n\).
For this draw, let \(q^{(s)}(a,x)=\Phi(a,x)^\top\theta^{(s)}\) be the weighted projection in \eqref{eq:posterior-projection} and \(r^{(s)}=f^{(s)}-q^{(s)}\) be the corresponding residual.

\medskip\noindent\emph{Step 1: Consistency of the summary, residual, and empirical distance.}
First consider a fixed function \(h\) with \(|h(A,X)|\leq M_h\) almost surely.
Let \(\E_{\rm post}\) and \(\operatorname{Var}_{\rm post}\) denote expectation and variance under \(\Pi_n(\cdot\mid\mathcal D_n)\). Since \(W^{(s)}\sim\operatorname{Dirichlet}(1,\ldots,1)\),
\[
\E_{\rm post}(W_i^{(s)})=\frac1n,\qquad
\E_{\rm post}(W_i^{(s)}W_j^{(s)})=\frac{1+\mathbf 1\{i=j\}}{n(n+1)}.
\]
It follows that
\begin{align*}
\E_{\rm post}\!\left\{\sum_iW_i^{(s)} h(A_i,X_i)\right\}
&=\frac1n\sum_i h(A_i,X_i),\\
\operatorname{Var}_{\rm post}\!\left\{\sum_iW_i^{(s)} h(A_i,X_i)\right\}
&=\frac{n^{-1}\sum_i h(A_i,X_i)^2-
 \{n^{-1}\sum_i h(A_i,X_i)\}^2}{n+1}\\
&\leq\frac{M_h^2}{n+1}.
\end{align*}
Splitting \(\sum_iW_i^{(s)} h(A_i,X_i)-\E_0\{h(A,X)\}\) around the sample mean \(n^{-1}\sum_i h(A_i,X_i)\) and applying Chebyshev's inequality under \(\Pi_n(\cdot\mid\mathcal D_n)\) gives, for every \(\varepsilon>0\),
\begin{equation}\label{eq:weighted-average}
\begin{aligned}
&\Pi_n\!\left(\left|\sum_iW_i^{(s)} h(A_i,X_i)-\E_0\{h(A,X)\}\right|>\varepsilon
 \ \middle|\ \mathcal D_n\right)\\
&\qquad\leq
\Pi_n\!\left(\left|\sum_iW_i^{(s)} h(A_i,X_i)-\frac1n\sum_i h(A_i,X_i)\right|>\frac\varepsilon2
 \ \middle|\ \mathcal D_n\right)\\
&\qquad\quad+\mathbf 1\!\left\{\left|\frac1n\sum_i h(A_i,X_i)-\E_0\{h(A,X)\}\right|>\frac\varepsilon2\right\}\\
&\qquad\leq
\frac{4M_h^2}{(n+1)\varepsilon^2}
+\mathbf 1\!\left\{\left|\frac1n\sum_i h(A_i,X_i)-\E_0\{h(A,X)\}\right|>\frac\varepsilon2\right\}
\longrightarrow0
\end{aligned}
\end{equation}
in probability under \(\Pr_0\) by the law of large numbers.

Let \(\norm{\cdot}\) denote the Euclidean vector norm and \(\norm{\cdot}_{\mathrm{op}}\) the induced matrix operator norm.
Since the components of \(\Phi=(\phi_1,\ldots,\phi_m)^\top\) are bounded on \(\mathcal S\cup\operatorname{supp}(D,X)\), we have \(M_\Phi=\sup_{\mathcal S\cup\operatorname{supp}(D,X)}\norm{\Phi}<\infty\).
Define the weighted Gram matrix
\[
G^{(s)}=\sum_iW_i^{(s)}\Phi(A_i,X_i)\Phi(A_i,X_i)^\top.
\]
Its \((j,k)\) entry is \(G_{jk}^{(s)}=\sum_iW_i^{(s)}\phi_j(A_i,X_i)\phi_k(A_i,X_i)\), while \(G_{jk}=\E_0\{\phi_j(A,X)\phi_k(A,X)\}\) and \(|\phi_j(A,X)\phi_k(A,X)|\leq\norm{\Phi(A,X)}^2\leq M_\Phi^2\) almost surely.
Since
\[
\norm{G^{(s)}-G}_{\mathrm{op}}
\leq\left\{\sum_{j,k=1}^m\bigl(G_{jk}^{(s)}-G_{jk}\bigr)^2\right\}^{1/2}
\leq m\max_{1\leq j,k\leq m}\bigl|G_{jk}^{(s)}-G_{jk}\bigr|,
\]
for every \(\varepsilon>0\),
\begin{align*}
\Pi_n(\norm{G^{(s)}-G}_{\mathrm{op}}>\varepsilon\mid\mathcal D_n)
&\leq\Pi_n\!\left(\max_{1\leq j,k\leq m}\bigl|G_{jk}^{(s)}-G_{jk}\bigr|>\frac{\varepsilon}{m}
 \ \middle|\ \mathcal D_n\right)\\
&\leq\sum_{j,k=1}^m\Pi_n\!\left(\bigl|G_{jk}^{(s)}-G_{jk}\bigr|>\frac{\varepsilon}{m}
 \ \middle|\ \mathcal D_n\right)
\longrightarrow0
\end{align*}
in probability by \eqref{eq:weighted-average} with \(h=\phi_j\phi_k\).
Since \(G\) and \(G^{(s)}\) are symmetric and \(G\) is positive definite, \(\lambda_{\min}(G^{(s)})\geq\lambda_{\min}(G)-\norm{G^{(s)}-G}_{\mathrm{op}}\) with \(\lambda_{\min}(G)>0\).
On \(\norm{G^{(s)}-G}_{\mathrm{op}}\leq\lambda_{\min}(G)/2\), we therefore have \(\lambda_{\min}(G^{(s)})\geq\lambda_{\min}(G)/2>0\), so \(G^{(s)}\) is invertible and \(\norm{(G^{(s)})^{-1}}_{\mathrm{op}}\leq2/\lambda_{\min}(G)\).
By the normal equations for \eqref{eq:posterior-projection},
\begin{align*}
G^{(s)}\theta^{(s)}
&=\sum_iW_i^{(s)}\Phi(A_i,X_i)f^{(s)}(A_i,X_i),\\
G^{(s)}\theta_V
&=\sum_iW_i^{(s)}\Phi(A_i,X_i)\Phi(A_i,X_i)^\top\theta_V
=\sum_iW_i^{(s)}\Phi(A_i,X_i)q_V(A_i,X_i).
\end{align*}
Hence, on \(\norm{G^{(s)}-G}_{\mathrm{op}}\leq\lambda_{\min}(G)/2\),
\begin{align*}
\theta^{(s)}-\theta_V
=(G^{(s)})^{-1}\biggl[&\sum_iW_i^{(s)}\Phi(A_i,X_i)
 \{f^{(s)}(A_i,X_i)-f_0(A_i,X_i)\}\\
&+\sum_iW_i^{(s)}\Phi(A_i,X_i)
 \{f_0(A_i,X_i)-q_V(A_i,X_i)\}\biggr],
\end{align*}
and therefore
\begin{align*}
\norm{\theta^{(s)}-\theta_V}
\leq\frac{2}{\lambda_{\min}(G)}\biggl[&M_\Phi\sup_{\mathcal S}|f^{(s)}-f_0|\\
&+\left\|\sum_iW_i^{(s)}\Phi(A_i,X_i)
 \{f_0(A_i,X_i)-q_V(A_i,X_i)\}\right\|\biggr].
\end{align*}
For the first term, \(\Pi_n(\sup_{\mathcal S}|f^{(s)}-f_0|>\varepsilon\mid\mathcal D_n)\longrightarrow0\) in probability for every \(\varepsilon>0\), as assumed in \eqref{eq:reg-consistency} of Theorem~\ref{thm:consistency}.
For the second term, under the regularity conditions, \(f_0\) is Lipschitz on each compact stratum support \(\mathcal S_{x_d}\) across the finitely many strata and hence bounded on \(\mathcal S\). Since \(\norm{\Phi}\leq M_\Phi\) and \(|q_V|=|\Phi^\top\theta_V|\leq M_\Phi\norm{\theta_V}\) on \(\mathcal S\cup\operatorname{supp}(D,X)\), each function \(\phi_j(a,x)\{f_0(a,x)-q_V(a,x)\}\) (\(j=1,\ldots,m\)) is bounded on \(\mathcal S\).
Moreover, since \(q_V(A,X)=\Phi(A,X)^\top\theta_V\), \eqref{eq:pop-normal} gives
\begin{align*}
\E_0[\Phi(A,X)\{f_0(A,X)-q_V(A,X)\}]
&=\E_0\{\Phi(A,X)f_0(A,X)\}
 -\E_0\{\Phi(A,X)\Phi(A,X)^\top\}\theta_V\\
&=\E_0\{\Phi(A,X)f_0(A,X)\}-G\theta_V=0,
\end{align*}
and
\begin{align*}
&\left\|\sum_iW_i^{(s)}\Phi(A_i,X_i)\{f_0(A_i,X_i)-q_V(A_i,X_i)\}\right\|\\
&\quad\leq\sqrt{m}\max_{1\leq j\leq m}\left|\sum_iW_i^{(s)}\phi_j(A_i,X_i)\{f_0(A_i,X_i)-q_V(A_i,X_i)\}\right|.
\end{align*}
Hence, for every \(\varepsilon>0\),
\begin{align*}
&\Pi_n(\norm{\theta^{(s)}-\theta_V}>\varepsilon\mid\mathcal D_n)\\
&\quad\leq\Pi_n\!\left\{\norm{G^{(s)}-G}_{\mathrm{op}}>\frac{\lambda_{\min}(G)}{2}
 \ \middle|\ \mathcal D_n\right\}\\
&\qquad+\Pi_n\!\left\{\norm{\theta^{(s)}-\theta_V}>\varepsilon,\ 
 \norm{G^{(s)}-G}_{\mathrm{op}}\leq\frac{\lambda_{\min}(G)}{2}
 \ \middle|\ \mathcal D_n\right\}\\
&\quad\leq\Pi_n\!\left\{\norm{G^{(s)}-G}_{\mathrm{op}}>\frac{\lambda_{\min}(G)}{2}
 \ \middle|\ \mathcal D_n\right\}\\
&\qquad+\Pi_n\!\left\{M_\Phi\sup_{\mathcal S}|f^{(s)}-f_0|>\frac{\lambda_{\min}(G)\varepsilon}{4}
 \ \middle|\ \mathcal D_n\right\}\\
&\qquad+\sum_{j=1}^m\Pi_n\!\left(\left|\sum_iW_i^{(s)}\phi_j(A_i,X_i)
 \{f_0(A_i,X_i)-q_V(A_i,X_i)\}\right|>\frac{\lambda_{\min}(G)\varepsilon}{4\sqrt{m}}
 \ \middle|\ \mathcal D_n\right)
\longrightarrow0
\end{align*}
in probability, using \eqref{eq:weighted-average} with \(h(a,x)=\phi_j(a,x)\{f_0(a,x)-q_V(a,x)\}\) for the last sum.
Since \(q^{(s)}-q_V=\Phi^\top(\theta^{(s)}-\theta_V)\) and \(r^{(s)}-r_V=(f^{(s)}-f_0)-(q^{(s)}-q_V)\), we have
\begin{align*}
\sup_{\mathcal S\cup\operatorname{supp}(D,X)}|q^{(s)}-q_V|
&\leq M_\Phi\norm{\theta^{(s)}-\theta_V},\\
\sup_{\mathcal S}|r^{(s)}-r_V|
&\leq\sup_{\mathcal S}|f^{(s)}-f_0|
 +M_\Phi\norm{\theta^{(s)}-\theta_V},
\end{align*}
and therefore, for every \(\varepsilon>0\),
\begin{equation}\label{eq:qr-consistency}
\begin{aligned}
\Pi_n\!\left(\sup_{\mathcal S\cup\operatorname{supp}(D,X)}|q^{(s)}-q_V|>\varepsilon\ \middle|\ \mathcal D_n\right)&\longrightarrow0,\\
\Pi_n\!\left(\sup_{\mathcal S}|r^{(s)}-r_V|>\varepsilon\ \middle|\ \mathcal D_n\right)&\longrightarrow0
\end{aligned}
\end{equation}
in probability.

Let \(\sigma_j=\sigma_j(P_0)\) and \(\widehat\sigma_j\) denote the population and sample standard deviations of coordinate \(j\) of \(Z\).
Under the regularity conditions, \(0<\sigma_j<\infty\) for each \(j\), so the empirical first and second moments converge to their population counterparts by the law of large numbers and
\begin{equation}\label{eq:nu-convergence}
\nu_n=\max_j\left|\frac{\sigma_j}{\widehat\sigma_j}-1\right|\longrightarrow0
\end{equation}
in probability.
Moreover, for any two values \(z,z'\) of \(Z\),
\begin{align*}
\left|\norm{z-z'}_n-\norm{z-z'}_{P_0}\right|
&=\left|\left\{\sum_j\left(\frac{z_j-z'_j}{\widehat\sigma_j}\right)^2\right\}^{1/2}
 -\left\{\sum_j\left(\frac{z_j-z'_j}{\sigma_j}\right)^2\right\}^{1/2}\right|\\
&\leq\left\{\sum_j\left(\frac{z_j-z'_j}{\widehat\sigma_j}
 -\frac{z_j-z'_j}{\sigma_j}\right)^2\right\}^{1/2}\\
&=\left\{\sum_j\left(\frac{\sigma_j}{\widehat\sigma_j}-1\right)^2
 \frac{(z_j-z'_j)^2}{\sigma_j^2}\right\}^{1/2}\\
&\leq \nu_n\left\{\sum_j\frac{(z_j-z'_j)^2}{\sigma_j^2}\right\}^{1/2}
=\nu_n\norm{z-z'}_{P_0},
\end{align*}
or equivalently
\begin{equation}\label{eq:norm-equiv}
(1-\nu_n)\norm{z-z'}_{P_0}\leq\norm{z-z'}_n\leq(1+\nu_n)\norm{z-z'}_{P_0}.
\end{equation}
Since \(f_0\) and the components of \(\Phi\) are Lipschitz across the finitely many stratum supports, \(r_V=f_0-\Phi^\top\theta_V\) satisfies
\begin{equation}\label{eq:rV-lipschitz}
|r_V(z,x_d)-r_V(z',x_d)|\leq L_*\norm{z-z'}_{P_0}
\end{equation}
on each \(\mathcal S_{x_d}\) for some \(L_*<\infty\).

\medskip\noindent\emph{Step 2: Consistency of the empirical and posterior-median benchmarks.}
For \eqref{eq:posterior-benchmark}, fix a stratum \(x_d\) and let \(Z'\sim P_{x_d}\).
For each \(z\in\mathcal S_{x_d}\), define
\[
F_z(t)=P_{x_d}\!\left\{\frac{|r_V(z,x_d)-r_V(Z',x_d)|}{\norm{z-Z'}_{P_0}}\leq t\right\},
\]
and for a distribution function \(F\) and \(u\in(0,1)\), let \(F^{-1}(u)\) denote its generalized-inverse \(u\)-quantile.
We first show that \(z\mapsto F_z^{-1}(p)\) is continuous on \(\mathcal S_{x_d}\).
Under the regularity conditions, each coordinate of \(Z'\) has a bounded density under \(P_{x_d}\), so \(P_{x_d}(Z'=z)=0\) for every \(z\in\mathcal S_{x_d}\).
For any sequence \(z_k\in\mathcal S_{x_d}\) converging to \(z\in\mathcal S_{x_d}\), continuity of \(r_V(\cdot,x_d)\) and the continuous mapping theorem therefore give
\[
\frac{|r_V(z_k,x_d)-r_V(Z',x_d)|}{\norm{z_k-Z'}_{P_0}}
\rightsquigarrow
\frac{|r_V(z,x_d)-r_V(Z',x_d)|}{\norm{z-Z'}_{P_0}}.
\]
By \eqref{eq:quantile-stability}, \(F_z^{-1}\) is continuous at \(p\), so Lemma~21.2 of \citet{van2000asymptotic} yields \(F_{z_k}^{-1}(p)\to F_z^{-1}(p)\).

Next, let \(H(v)=P_{x_d}(Z'\leq v)\) denote the distribution function of \(Z'\).
For \(z\in\mathcal S_{x_d}\), a function \(\widetilde r\), and a random vector \(\widetilde Z\in\mathcal S_{x_d}\) with \(\Pr(\widetilde Z=z)=0\), define
\[
\widetilde F(t)=\Pr\!\left\{\frac{|\widetilde r(z,x_d)-\widetilde r(\widetilde Z,x_d)|}{\norm{z-\widetilde Z}_{P_0}}\leq t\right\}.
\]
Then for every \(\zeta>0\), there exists \(\delta>0\) such that
\begin{equation}\label{eq:quantile-perturbation}
\bigl|\widetilde F^{-1}(p)-F_z^{-1}(p)\bigr|\leq\zeta
\end{equation}
for all \(z\in\mathcal S_{x_d}\) whenever \(\sup_{w\in\mathcal S_{x_d}}|\widetilde r(w,x_d)-r_V(w,x_d)|\leq\delta\) and \(\sup_v|\Pr(\widetilde Z\leq v)-H(v)|\leq\delta\).
Indeed, otherwise there would exist sequences \(z_k\in\mathcal S_{x_d}\), \(\widetilde r_k\), and \(\widetilde Z_k\) with \(\Pr(\widetilde Z_k=z_k)=0\), \(\sup_{w\in\mathcal S_{x_d}}|\widetilde r_k(w,x_d)-r_V(w,x_d)|\to0\), and \(\sup_v|\Pr(\widetilde Z_k\leq v)-H(v)|\to0\), whose slope distribution functions \(\widetilde F_k\) satisfy \(|\widetilde F_k^{-1}(p)-F_{z_k}^{-1}(p)|>\zeta\).
By compactness of \(\mathcal S_{x_d}\), \(z_k\) has a subsequence converging to some \(z\in\mathcal S_{x_d}\).
Along this subsequence, \(\widetilde Z_k\rightsquigarrow Z'\), so the continuous mapping theorem gives \(\norm{z_k-\widetilde Z_k}_{P_0}\rightsquigarrow\norm{z-Z'}_{P_0}\) and \(|r_V(z_k,x_d)-r_V(\widetilde Z_k,x_d)|/\norm{z_k-\widetilde Z_k}_{P_0}\rightsquigarrow|r_V(z,x_d)-r_V(Z',x_d)|/\norm{z-Z'}_{P_0}\).
Because
\begin{align*}
&\left|\frac{|\widetilde r_k(z_k,x_d)-\widetilde r_k(\widetilde Z_k,x_d)|}{\norm{z_k-\widetilde Z_k}_{P_0}}
-\frac{|r_V(z_k,x_d)-r_V(\widetilde Z_k,x_d)|}{\norm{z_k-\widetilde Z_k}_{P_0}}\right|\\
&\quad\leq\frac{|\widetilde r_k(z_k,x_d)-r_V(z_k,x_d)|+|\widetilde r_k(\widetilde Z_k,x_d)-r_V(\widetilde Z_k,x_d)|}{\norm{z_k-\widetilde Z_k}_{P_0}}\\
&\quad\leq\frac{2\sup_{w\in\mathcal S_{x_d}}|\widetilde r_k(w,x_d)-r_V(w,x_d)|}{\norm{z_k-\widetilde Z_k}_{P_0}}
\longrightarrow0
\end{align*}
in probability, Slutsky's theorem and Lemma~21.2 of \citet{van2000asymptotic} give \(\widetilde F_k^{-1}(p)\to F_z^{-1}(p)\), so both \(\widetilde F_k^{-1}(p)\) and \(F_{z_k}^{-1}(p)\) converge to \(F_z^{-1}(p)\), a contradiction.

Let \(\mathcal I_{x_d}=\{i:X_{d,i}=x_d\}\) denote the index set of stratum \(x_d\), with size \(n_{x_d}=|\mathcal I_{x_d}|\).
Since \(P_0(X_d=x_d)>0\), \(n_{x_d}\to\infty\) in probability.
Conditional on \(X_{d,1},\ldots,X_{d,n}\), the predictors \(\{Z_i:i\in\mathcal I_{x_d}\}\) are independent with law \(P_{x_d}\), so almost surely they lie in \(\mathcal S_{x_d}\) and are pairwise distinct (\(Z_j\ne Z_i\) for \(j\ne i\)), meaning that \(\mathcal J_i=\{j:X_{d,j}=x_d,\ Z_j\ne Z_i\}\) in \eqref{eq:posterior-benchmark} consists of all \(n_{x_d}-1\) indices \(j\in\mathcal I_{x_d}\) with \(j\ne i\) for each \(i\in\mathcal I_{x_d}\).
Set \(\widehat H_n(v)=n_{x_d}^{-1}\sum_{j\in\mathcal I_{x_d}}\mathbf 1(Z_j\leq v)\) and \(\widehat H_{n,-i}(v)=(n_{x_d}-1)^{-1}\sum_{j\in\mathcal I_{x_d}\setminus\{i\}}\mathbf 1(Z_j\leq v)\) (\(i\in\mathcal I_{x_d}\)).
For simplicity, throughout what follows we assume \(n_{x_d}\geq2\), so that \(\widehat H_n\) and \(\widehat H_{n,-i}\) are always well defined, although under the regularity conditions in Appendix~\ref{app:regularity} the proof extends to \(n_{x_d}<2\) with minimal adjustments.
For every \(i\in\mathcal I_{x_d}\) and every \(v\),
\[
\bigl|\widehat H_{n,-i}(v)-\widehat H_n(v)\bigr|
=\left|\frac{n_{x_d}\widehat H_n(v)-\mathbf 1(Z_i\leq v)}{n_{x_d}-1}-\widehat H_n(v)\right|
=\frac{\bigl|\widehat H_n(v)-\mathbf 1(Z_i\leq v)\bigr|}{n_{x_d}-1}
\leq\frac{1}{n_{x_d}-1},
\]
and \(|\widehat H_{n,-i}(v)-H(v)|\leq|\widehat H_{n,-i}(v)-\widehat H_n(v)|+|\widehat H_n(v)-H(v)|\), so \(\max_{i\in\mathcal I_{x_d}}\sup_v|\widehat H_{n,-i}(v)-H(v)|\leq\sup_v|\widehat H_n(v)-H(v)|+(n_{x_d}-1)^{-1}\).
By the Glivenko--Cantelli theorem, \(\Pr_0(\allowbreak\sup_v|\widehat H_n(v)-H(v)|>\zeta\mid\allowbreak X_{d,1},\ldots,X_{d,n})\to0\) as \(n_{x_d}\to\infty\) for every \(\zeta>0\).
Since \(n_{x_d}\to\infty\) in probability, \(\sup_v|\widehat H_n(v)-H(v)|\to0\) and hence
\begin{equation}\label{eq:emp-cdf-unif}
\max_{i\in\mathcal I_{x_d}}\sup_v\bigl|\widehat H_{n,-i}(v)-H(v)\bigr|\longrightarrow0
\end{equation}
in probability.

By \eqref{eq:benchmark}, \(L_{r_V}^{\mathrm{obs}}(x_d)=\sup_{z\in\mathcal S_{x_d}}F_z^{-1}(p)\).
Since \(z\mapsto F_z^{-1}(p)\) is continuous on the compact set \(\mathcal S_{x_d}\), this supremum is attained at some \(z_*\in\mathcal S_{x_d}\).
For any \(\zeta>0\), there is a relative neighborhood \(\mathcal N_*\) of \(z_*\) in \(\mathcal S_{x_d}\) on which \(F_z^{-1}(p)>L_{r_V}^{\mathrm{obs}}(x_d)-\zeta\).
Because \(z_*\) belongs to the support of \(P_{x_d}\), \(P_{x_d}(\mathcal N_*)>0\).
If some \(Z_i\) (\(i\in\mathcal I_{x_d}\)) lies in \(\mathcal N_*\), then \(\max_{j\in\mathcal I_{x_d}}F_{Z_j}^{-1}(p)\geq F_{Z_i}^{-1}(p)>L_{r_V}^{\mathrm{obs}}(x_d)-\zeta\); hence,
\begin{equation}\label{eq:anchor-tail}
\begin{aligned}
\Pr_0\!\left\{L_{r_V}^{\mathrm{obs}}(x_d)-\max_{i\in\mathcal I_{x_d}}F_{Z_i}^{-1}(p)\geq\zeta\right\}
&\leq\Pr_0\!\left(Z_i\notin\mathcal N_*\text{ for all }i\in\mathcal I_{x_d}\right)\\
&=\E_0\!\left\{\Pr_0\!\left(Z_i\notin\mathcal N_*\text{ for all }i\in\mathcal I_{x_d}\ \middle|\ X_{d,1},\ldots,X_{d,n}\right)\right\}\\
&=\E_0\!\left[\{1-P_{x_d}(\mathcal N_*)\}^{n_{x_d}}\right]\longrightarrow0,
\end{aligned}
\end{equation}
since \(n_{x_d}\to\infty\) in probability.

Now let \(\mathcal B_n\) be the event on which \(\nu_n<1\) and the predictors \(\{Z_i:i\in\mathcal I_{x_d}\}\) lie in \(\mathcal S_{x_d}\) and are pairwise distinct, so that the empirical slopes in \eqref{eq:posterior-benchmark} are well defined.
Since, by \eqref{eq:nu-convergence} and the regularity conditions, \(\nu_n\to0\) in probability and the latter condition holds almost surely, \(\Pr_0(\mathcal B_n)\to1\).
On \(\mathcal B_n\), for each \(i\in\mathcal I_{x_d}\), define
\[
\widehat F_i(t)
=\frac{1}{n_{x_d}-1}\sum_{j\in\mathcal I_{x_d}\setminus\{i\}}\mathbf 1\!\left\{
\frac{|r^{(s)}(Z_i,x_d)-r^{(s)}(Z_j,x_d)|}{\norm{Z_i-Z_j}_{P_0}}\leq t\right\}.
\]
Conditional on \(\mathcal D_n\) and \(r^{(s)}\), let \(\widetilde Z\) be uniform on \(\{Z_j:j\in\mathcal I_{x_d}\setminus\{i\}\}\); then \(\widetilde Z\) has distribution function \(\widehat H_{n,-i}\), and \(\widehat F_i\) is the distribution function of \(|r^{(s)}(Z_i,x_d)-r^{(s)}(\widetilde Z,x_d)|/\norm{Z_i-\widetilde Z}_{P_0}\).
Because \(Z_j\in\mathcal S_{x_d}\) and \(Z_j\ne Z_i\) for all \(j\in\mathcal I_{x_d}\setminus\{i\}\) on \(\mathcal B_n\), we have \(\widetilde Z\in\mathcal S_{x_d}\) and \(\Pr(\widetilde Z=Z_i\mid\mathcal D_n,r^{(s)})=0\).
By \eqref{eq:quantile-perturbation}, for every \(\varepsilon>0\) there exists \(\delta>0\) such that, on \(\mathcal B_n\),
\[
\max_{i\in\mathcal I_{x_d}}\bigl|\widehat F_i^{-1}(p)-F_{Z_i}^{-1}(p)\bigr|\leq\varepsilon
\]
whenever \(\max_{i\in\mathcal I_{x_d}}\sup_v\bigl|\widehat H_{n,-i}(v)-H(v)\bigr|\leq\delta\) and \(\sup_{z\in\mathcal S_{x_d}}|r^{(s)}(z,x_d)-r_V(z,x_d)|\leq\delta\).
Since \(\sup_{z\in\mathcal S_{x_d}}|r^{(s)}(z,x_d)-r_V(z,x_d)|\leq\sup_{\mathcal S}|r^{(s)}-r_V|\), on \(\mathcal B_n\) we have
\begin{align*}
&\left\{\max_{i\in\mathcal I_{x_d}}\bigl|\widehat F_i^{-1}(p)-F_{Z_i}^{-1}(p)\bigr|>\varepsilon\right\}\\
&\quad\subseteq\left\{\max_{i\in\mathcal I_{x_d}}\sup_v\bigl|\widehat H_{n,-i}(v)-H(v)\bigr|>\delta\right\}
 \cup\left\{\sup_{\mathcal S}|r^{(s)}-r_V|>\delta\right\},
\end{align*}
and hence
\begin{equation}\label{eq:emp-slope-quantile-consistency}
\begin{aligned}
&\mathbf 1(\mathcal B_n)\,\Pi_n\!\left(\max_{i\in\mathcal I_{x_d}}\bigl|\widehat F_i^{-1}(p)-F_{Z_i}^{-1}(p)\bigr|>\varepsilon\ \middle|\ \mathcal D_n\right)\\
&\quad\leq\mathbf 1\!\left\{\max_{i\in\mathcal I_{x_d}}\sup_v\bigl|\widehat H_{n,-i}(v)-H(v)\bigr|>\delta\right\}
 +\Pi_n\!\left(\sup_{\mathcal S}|r^{(s)}-r_V|>\delta\ \middle|\ \mathcal D_n\right)
\longrightarrow0
\end{aligned}
\end{equation}
in probability by \eqref{eq:qr-consistency} and \eqref{eq:emp-cdf-unif}.

Moreover, on \(\mathcal B_n\), by \eqref{eq:norm-equiv} and \(\nu_n<1\), every \(j\in\mathcal I_{x_d}\setminus\{i\}\) satisfies
\begin{align*}
\frac{1}{1+\nu_n}\frac{|r^{(s)}(Z_i,x_d)-r^{(s)}(Z_j,x_d)|}{\norm{Z_i-Z_j}_{P_0}}
&\leq\frac{|r^{(s)}(Z_i,x_d)-r^{(s)}(Z_j,x_d)|}{\norm{Z_i-Z_j}_n}\\
&\leq\frac{1}{1-\nu_n}\frac{|r^{(s)}(Z_i,x_d)-r^{(s)}(Z_j,x_d)|}{\norm{Z_i-Z_j}_{P_0}}.
\end{align*}
Taking sample \(p\)-quantiles over \(j\in\mathcal I_{x_d}\setminus\{i\}\) and the maximum over \(i\in\mathcal I_{x_d}\) in \eqref{eq:posterior-benchmark} gives
\[
\frac{1}{1+\nu_n}\max_{i\in\mathcal I_{x_d}}\widehat F_i^{-1}(p)
\leq L_{n,r^{(s)}}^{\mathrm{obs}}(x_d)
\leq\frac{1}{1-\nu_n}\max_{i\in\mathcal I_{x_d}}\widehat F_i^{-1}(p),
\]
so
\[
-\frac{\nu_n}{1+\nu_n}\max_{i\in\mathcal I_{x_d}}\widehat F_i^{-1}(p)
\leq L_{n,r^{(s)}}^{\mathrm{obs}}(x_d)-\max_{i\in\mathcal I_{x_d}}\widehat F_i^{-1}(p)
\leq\frac{\nu_n}{1-\nu_n}\max_{i\in\mathcal I_{x_d}}\widehat F_i^{-1}(p),
\]
and hence, as \(1+\nu_n\geq1-\nu_n>0\),
\[
\left|L_{n,r^{(s)}}^{\mathrm{obs}}(x_d)-\max_{i\in\mathcal I_{x_d}}\widehat F_i^{-1}(p)\right|
\leq\frac{\nu_n}{1-\nu_n}\max_{i\in\mathcal I_{x_d}}\widehat F_i^{-1}(p).
\]
Since \(Z_i\in\mathcal S_{x_d}\) for each \(i\in\mathcal I_{x_d}\), \eqref{eq:benchmark} and \eqref{eq:rV-lipschitz} give \(\max_{i\in\mathcal I_{x_d}}F_{Z_i}^{-1}(p)\leq\sup_{z\in\mathcal S_{x_d}}F_z^{-1}(p)=L_{r_V}^{\mathrm{obs}}(x_d)\leq L_*\).
Furthermore,
\[
\left|\max_{i\in\mathcal I_{x_d}}\widehat F_i^{-1}(p)-\max_{i\in\mathcal I_{x_d}}F_{Z_i}^{-1}(p)\right|
\leq\max_{i\in\mathcal I_{x_d}}\bigl|\widehat F_i^{-1}(p)-F_{Z_i}^{-1}(p)\bigr|,
\]
so \(\max_{i\in\mathcal I_{x_d}}\widehat F_i^{-1}(p)\leq L_*+\max_{i\in\mathcal I_{x_d}}\bigl|\widehat F_i^{-1}(p)-F_{Z_i}^{-1}(p)\bigr|\).
By the triangle inequality,
\begin{equation}\label{eq:benchmark-error}
\begin{aligned}
&\bigl|L_{n,r^{(s)}}^{\mathrm{obs}}(x_d)-L_{r_V}^{\mathrm{obs}}(x_d)\bigr|\\
&\quad\leq\left|L_{n,r^{(s)}}^{\mathrm{obs}}(x_d)-\max_{i\in\mathcal I_{x_d}}\widehat F_i^{-1}(p)\right|
 +\left|\max_{i\in\mathcal I_{x_d}}\widehat F_i^{-1}(p)-\max_{i\in\mathcal I_{x_d}}F_{Z_i}^{-1}(p)\right|\\
&\qquad+\left|\max_{i\in\mathcal I_{x_d}}F_{Z_i}^{-1}(p)-L_{r_V}^{\mathrm{obs}}(x_d)\right|\\
&\quad\leq\frac{\nu_n}{1-\nu_n}\left\{L_*+\max_{i\in\mathcal I_{x_d}}\bigl|\widehat F_i^{-1}(p)-F_{Z_i}^{-1}(p)\bigr|\right\}
 +\max_{i\in\mathcal I_{x_d}}\bigl|\widehat F_i^{-1}(p)-F_{Z_i}^{-1}(p)\bigr|\\
&\qquad+\left\{L_{r_V}^{\mathrm{obs}}(x_d)-\max_{i\in\mathcal I_{x_d}}F_{Z_i}^{-1}(p)\right\}\\
&\quad=\frac{\nu_n}{1-\nu_n}L_*
 +\frac{1}{1-\nu_n}\max_{i\in\mathcal I_{x_d}}\bigl|\widehat F_i^{-1}(p)-F_{Z_i}^{-1}(p)\bigr|
 +\left\{L_{r_V}^{\mathrm{obs}}(x_d)-\max_{i\in\mathcal I_{x_d}}F_{Z_i}^{-1}(p)\right\}.
\end{aligned}
\end{equation}
By \eqref{eq:nu-convergence}, \eqref{eq:anchor-tail}, and \eqref{eq:emp-slope-quantile-consistency}, \eqref{eq:benchmark-error} gives, for every \(\varepsilon>0\),
\[
\mathbf 1(\mathcal B_n)\,\Pi_n\!\left(
 \left|L_{n,r^{(s)}}^{\mathrm{obs}}(x_d)-L_{r_V}^{\mathrm{obs}}(x_d)\right|>\varepsilon
 \ \middle|\ \mathcal D_n\right)\longrightarrow0
\]
in probability.
Since \(\Pr_0(\mathcal B_n)\to1\), it follows that
\begin{align*}
&\Pi_n\!\left(
 \left|L_{n,r^{(s)}}^{\mathrm{obs}}(x_d)-L_{r_V}^{\mathrm{obs}}(x_d)\right|>\varepsilon
 \ \middle|\ \mathcal D_n\right)\\
&\quad\leq\mathbf 1(\mathcal B_n^c)
 +\mathbf 1(\mathcal B_n)\,\Pi_n\!\left(
 \left|L_{n,r^{(s)}}^{\mathrm{obs}}(x_d)-L_{r_V}^{\mathrm{obs}}(x_d)\right|>\varepsilon
 \ \middle|\ \mathcal D_n\right)
\longrightarrow0
\end{align*}
in probability.

For the posterior median in \eqref{eq:posterior-median-benchmark},
\[
\widehat L_V^{\mathrm{obs}}(x_d)
=\inf\left\{t\in\mathbb R:\Pi_n\!\left(L_{n,r^{(s)}}^{\mathrm{obs}}(x_d)\leq t\ \middle|\ \mathcal D_n\right)\geq\frac12\right\},
\]
we therefore have, for every \(\varepsilon>0\),
\begin{align*}
&\Pr_0\!\left(\bigl|\widehat L_V^{\mathrm{obs}}(x_d)-L_{r_V}^{\mathrm{obs}}(x_d)\bigr|>\varepsilon\right)\\
&\quad=\Pr_0\!\left\{\widehat L_V^{\mathrm{obs}}(x_d)<L_{r_V}^{\mathrm{obs}}(x_d)-\varepsilon\right\}
 +\Pr_0\!\left\{\widehat L_V^{\mathrm{obs}}(x_d)>L_{r_V}^{\mathrm{obs}}(x_d)+\varepsilon\right\}\\
&\quad\leq\Pr_0\!\left\{\Pi_n\!\left(L_{n,r^{(s)}}^{\mathrm{obs}}(x_d)<L_{r_V}^{\mathrm{obs}}(x_d)-\varepsilon\ \middle|\ \mathcal D_n\right)\geq\frac12\right\}\\
&\qquad+\Pr_0\!\left\{\Pi_n\!\left(L_{n,r^{(s)}}^{\mathrm{obs}}(x_d)\leq L_{r_V}^{\mathrm{obs}}(x_d)+\varepsilon\ \middle|\ \mathcal D_n\right)<\frac12\right\}\\
&\quad=\Pr_0\!\left\{\Pi_n\!\left(L_{n,r^{(s)}}^{\mathrm{obs}}(x_d)<L_{r_V}^{\mathrm{obs}}(x_d)-\varepsilon\ \middle|\ \mathcal D_n\right)\geq\frac12\right\}\\
&\qquad+\Pr_0\!\left\{\Pi_n\!\left(L_{n,r^{(s)}}^{\mathrm{obs}}(x_d)>L_{r_V}^{\mathrm{obs}}(x_d)+\varepsilon\ \middle|\ \mathcal D_n\right)>\frac12\right\}\\
&\quad\leq2\Pr_0\!\left\{\Pi_n\!\left(\bigl|L_{n,r^{(s)}}^{\mathrm{obs}}(x_d)-L_{r_V}^{\mathrm{obs}}(x_d)\bigr|>\varepsilon\ \middle|\ \mathcal D_n\right)\geq\frac12\right\}
\longrightarrow0.
\end{align*}
Since there are finitely many strata,
\begin{equation}\label{eq:benchmark-max-consistency}
\max_{x_d}\left|\widehat L_V^{\mathrm{obs}}(x_d)-L_{r_V}^{\mathrm{obs}}(x_d)\right|\longrightarrow0
\end{equation}
in probability.

\medskip\noindent\emph{Step 3: Consistency of the empirical projections.}
Recall that in \eqref{eq:posterior-center-radius}, \(Z_i^{\mathrm{pol}}=(D_i,X_{c,i})\) and \(U_{n,i}=\argmin_{v\in\mathcal H_{X_{d,i}}}\norm{Z_i^{\mathrm{pol}}-v}_n\) for \(i=1,\ldots,n\).
Let \(U_i=\argmin_{v\in\mathcal H_{X_{d,i}}}\norm{Z_i^{\mathrm{pol}}-v}_{P_0}\).
We bound \(\norm{U_{n,i}-U_i}_{P_0}\) and \(\bigl|\norm{Z_i^{\mathrm{pol}}-U_{n,i}}_n-\norm{Z_i^{\mathrm{pol}}-U_i}_{P_0}\bigr|\).
Under the regularity conditions, \(\mathcal S\) and \(\operatorname{supp}(D,X)\) lie in a common compact set.
Since each population standard deviation \(\sigma_j\) in \(\norm{\cdot}_{P_0}\) is positive, there is a finite constant \(M_*\) such that \(\norm{Z_i^{\mathrm{pol}}-v}_{P_0}\leq M_*\) for all \(i=1,\ldots,n\) and \((v,X_{d,i})\in\mathcal S\) almost surely.
Because \((U_i,X_{d,i})\) and \((U_{n,i},X_{d,i})\) lie in the positivity region \(\mathcal H\subseteq\mathcal S\), we have \(\norm{Z_i^{\mathrm{pol}}-U_i}_{P_0}\leq M_*\) and \(\norm{Z_i^{\mathrm{pol}}-U_{n,i}}_{P_0}\leq M_*\).
Recall from \eqref{eq:nu-convergence} that \(\nu_n=\max_j|\sigma_j/\widehat\sigma_j-1|\).
By \eqref{eq:norm-equiv}, for each \(i=1,\ldots,n\),
\begin{align*}
\bigl|\norm{Z_i^{\mathrm{pol}}-U_i}_n-\norm{Z_i^{\mathrm{pol}}-U_i}_{P_0}\bigr|
&\leq\nu_n\norm{Z_i^{\mathrm{pol}}-U_i}_{P_0}\leq\nu_n M_*,\\
\bigl|\norm{Z_i^{\mathrm{pol}}-U_{n,i}}_n-\norm{Z_i^{\mathrm{pol}}-U_{n,i}}_{P_0}\bigr|
&\leq\nu_n\norm{Z_i^{\mathrm{pol}}-U_{n,i}}_{P_0}\leq\nu_n M_*.
\end{align*}
Optimality of \(U_i\) under \(\norm{\cdot}_{P_0}\) and of \(U_{n,i}\) under \(\norm{\cdot}_n\) on \(\mathcal H_{X_{d,i}}\) therefore gives
\[
\begin{aligned}
\norm{Z_i^{\mathrm{pol}}-U_i}_{P_0}-\nu_n M_*
&\leq\norm{Z_i^{\mathrm{pol}}-U_{n,i}}_{P_0}-\nu_n M_*
\leq\norm{Z_i^{\mathrm{pol}}-U_{n,i}}_n\\
&\leq\norm{Z_i^{\mathrm{pol}}-U_i}_n
\leq\norm{Z_i^{\mathrm{pol}}-U_i}_{P_0}+\nu_n M_*,
\end{aligned}
\]
so
\[
\norm{Z_i^{\mathrm{pol}}-U_{n,i}}_{P_0}
\leq\norm{Z_i^{\mathrm{pol}}-U_i}_{P_0}+2\nu_n M_*,
\qquad
\bigl|\norm{Z_i^{\mathrm{pol}}-U_{n,i}}_n-\norm{Z_i^{\mathrm{pol}}-U_i}_{P_0}\bigr|
\leq\nu_n M_*.
\]
Moreover, since \(\mathcal H_{X_{d,i}}\) is closed and convex,
\begin{align*}
\norm{U_{n,i}-U_i}_{P_0}^2
&\leq\norm{Z_i^{\mathrm{pol}}-U_{n,i}}_{P_0}^2-\norm{Z_i^{\mathrm{pol}}-U_i}_{P_0}^2\\
&\leq\bigl(\norm{Z_i^{\mathrm{pol}}-U_i}_{P_0}+2\nu_n M_*\bigr)^2-\norm{Z_i^{\mathrm{pol}}-U_i}_{P_0}^2\\
&=4\nu_n M_*\norm{Z_i^{\mathrm{pol}}-U_i}_{P_0}+4\nu_n^2 M_*^2
\leq4\nu_n(1+\nu_n)M_*^2.
\end{align*}
Because \(\nu_n\to0\) in probability by \eqref{eq:nu-convergence},
\begin{equation}\label{eq:projection-consistency}
\begin{aligned}
\max_{i\leq n}\norm{U_{n,i}-U_i}_{P_0}&\longrightarrow0,\\
\max_{i\leq n}\bigl|\norm{Z_i^{\mathrm{pol}}-U_{n,i}}_n-\norm{Z_i^{\mathrm{pol}}-U_i}_{P_0}\bigr|&\longrightarrow0
\end{aligned}
\end{equation}
in probability.

\medskip\noindent\emph{Step 4: Consistency of the interval endpoints.}
For the population effect bounds \(b_V^\pm\), recall that \(U\) is the projection of \(Z^{\mathrm{pol}}=(D,X_c)\) onto \(\mathcal H_{X_d}\) under \(\norm{\cdot}_{P_0}\).
Define
\[
\begin{aligned}
h_V^\pm(A,X)
&=f_0(U,X_d)-f_0(A,X)+q_V(D,X)-q_V(U,X_d)\pm\Gamma L_{r_V}^{\mathrm{obs}}(X_d)\norm{Z^{\mathrm{pol}}-U}_{P_0}\\
&=r_V(U,X_d)-f_0(A,X)+q_V(D,X)\pm\Gamma L_{r_V}^{\mathrm{obs}}(X_d)\norm{Z^{\mathrm{pol}}-U}_{P_0},
\end{aligned}
\]
so that \(b_V^\pm=\E_0\{h_V^\pm(A,X)\}\) by \eqref{eq:bounds} and \eqref{eq:calibration}.
Since \((U,X_d)\in\mathcal H\subseteq\mathcal S\), \(f_0\) and \(r_V\) are bounded on \(\mathcal S\), \(q_V\) is bounded on \(\operatorname{supp}(D,X)\), \(L_{r_V}^{\mathrm{obs}}(X_d)\leq L_*\), and \(\norm{Z^{\mathrm{pol}}-U}_{P_0}\leq M_*\), the function \(h_V^\pm(A,X)\) is bounded almost surely.
By \eqref{eq:weighted-average} with \(h=h_V^\pm\), for every \(\varepsilon>0\),
\begin{equation}\label{eq:hV-weighted-average}
\Pi_n\!\left(\left|\sum_{i=1}^nW_i^{(s)}h_V^\pm(A_i,X_i)-b_V^\pm\right|>\varepsilon\ \middle|\ \mathcal D_n\right)\longrightarrow0
\end{equation}
in probability.

In \eqref{eq:posterior-center-radius}, since \(r^{(s)}=f^{(s)}-q^{(s)}\),
\[
\begin{aligned}
b_n^\pm(f^{(s)},P^{(s)})
&=\sum_{i=1}^nW_i^{(s)}\bigl\{
 r^{(s)}(U_{n,i},X_{d,i})-f^{(s)}(A_i,X_i)+q^{(s)}(D_i,X_i)\\
&\qquad\qquad\quad\pm\Gamma\widehat L_V^{\mathrm{obs}}(X_{d,i})\norm{Z_i^{\mathrm{pol}}-U_{n,i}}_n\bigr\}.
\end{aligned}
\]
For each \(i=1,\ldots,n\),
\begin{align*}
&\Bigl|\bigl\{r^{(s)}(U_{n,i},X_{d,i})-f^{(s)}(A_i,X_i)+q^{(s)}(D_i,X_i)
 \pm\Gamma\widehat L_V^{\mathrm{obs}}(X_{d,i})\norm{Z_i^{\mathrm{pol}}-U_{n,i}}_n\bigr\}\\
&\qquad-h_V^\pm(A_i,X_i)\Bigr|\\
&\quad=\Bigl|\bigl\{r^{(s)}(U_{n,i},X_{d,i})-r_V(U_i,X_{d,i})\bigr\}
 -\bigl\{f^{(s)}(A_i,X_i)-f_0(A_i,X_i)\bigr\}\\
&\qquad\quad+\bigl\{q^{(s)}(D_i,X_i)-q_V(D_i,X_i)\bigr\}\\
&\qquad\quad\pm\Gamma\Bigl\{\widehat L_V^{\mathrm{obs}}(X_{d,i})\norm{Z_i^{\mathrm{pol}}-U_{n,i}}_n-L_{r_V}^{\mathrm{obs}}(X_{d,i})\norm{Z_i^{\mathrm{pol}}-U_i}_{P_0}\Bigr\}\Bigr|\\
&\quad=\Bigl|\bigl\{r^{(s)}(U_{n,i},X_{d,i})-r_V(U_{n,i},X_{d,i})\bigr\}
 +\bigl\{r_V(U_{n,i},X_{d,i})-r_V(U_i,X_{d,i})\bigr\}\\
&\qquad\quad-\bigl\{f^{(s)}(A_i,X_i)-f_0(A_i,X_i)\bigr\}
 +\bigl\{q^{(s)}(D_i,X_i)-q_V(D_i,X_i)\bigr\}\\
&\qquad\quad\pm\Gamma\bigl\{\widehat L_V^{\mathrm{obs}}(X_{d,i})-L_{r_V}^{\mathrm{obs}}(X_{d,i})\bigr\}\norm{Z_i^{\mathrm{pol}}-U_{n,i}}_n\\
&\qquad\quad\pm\Gamma L_{r_V}^{\mathrm{obs}}(X_{d,i})\bigl\{\norm{Z_i^{\mathrm{pol}}-U_{n,i}}_n-\norm{Z_i^{\mathrm{pol}}-U_i}_{P_0}\bigr\}\Bigr|\\
&\quad\leq\bigl|r^{(s)}(U_{n,i},X_{d,i})-r_V(U_{n,i},X_{d,i})\bigr|
 +\bigl|r_V(U_{n,i},X_{d,i})-r_V(U_i,X_{d,i})\bigr|\\
&\qquad+\bigl|f^{(s)}(A_i,X_i)-f_0(A_i,X_i)\bigr|
 +\bigl|q^{(s)}(D_i,X_i)-q_V(D_i,X_i)\bigr|\\
&\qquad+\Gamma\bigl|\widehat L_V^{\mathrm{obs}}(X_{d,i})-L_{r_V}^{\mathrm{obs}}(X_{d,i})\bigr|\norm{Z_i^{\mathrm{pol}}-U_{n,i}}_n\\
&\qquad+\Gamma L_{r_V}^{\mathrm{obs}}(X_{d,i})\bigl|\norm{Z_i^{\mathrm{pol}}-U_{n,i}}_n-\norm{Z_i^{\mathrm{pol}}-U_i}_{P_0}\bigr|.
\end{align*}
By \eqref{eq:rV-lipschitz}, \(\bigl|r_V(U_{n,i},X_{d,i})-r_V(U_i,X_{d,i})\bigr|\leq L_*\norm{U_{n,i}-U_i}_{P_0}\).
Since \(L_{r_V}^{\mathrm{obs}}(X_{d,i})\leq L_*\) and \(\norm{Z_i^{\mathrm{pol}}-U_{n,i}}_n\leq(1+\nu_n)M_*\), averaging over \(i=1,\ldots,n\) with the weights \(W_i^{(s)}\) gives
\begin{equation}\label{eq:endpoint-error}
\begin{aligned}
&\left|b_n^\pm(f^{(s)},P^{(s)})-\sum_{i=1}^nW_i^{(s)}h_V^\pm(A_i,X_i)\right|\\
&\quad\leq\sum_{i=1}^nW_i^{(s)}\Bigl|\bigl\{r^{(s)}(U_{n,i},X_{d,i})-f^{(s)}(A_i,X_i)+q^{(s)}(D_i,X_i)\\
&\qquad\qquad\qquad\quad\pm\Gamma\widehat L_V^{\mathrm{obs}}(X_{d,i})\norm{Z_i^{\mathrm{pol}}-U_{n,i}}_n\bigr\}-h_V^\pm(A_i,X_i)\Bigr|\\
&\quad\leq\sup_{\mathcal S}|r^{(s)}-r_V|
 +L_*\max_{i\leq n}\norm{U_{n,i}-U_i}_{P_0}\\
&\qquad+\sup_{\mathcal S}|f^{(s)}-f_0|
 +\sup_{\operatorname{supp}(D,X)}|q^{(s)}-q_V|\\
&\qquad+\Gamma(1+\nu_n)M_*\max_{x_d}\bigl|\widehat L_V^{\mathrm{obs}}(x_d)-L_{r_V}^{\mathrm{obs}}(x_d)\bigr|\\
&\qquad+\Gamma L_*\max_{i\leq n}\bigl|\norm{Z_i^{\mathrm{pol}}-U_{n,i}}_n-\norm{Z_i^{\mathrm{pol}}-U_i}_{P_0}\bigr|.
\end{aligned}
\end{equation}
By \eqref{eq:reg-consistency}, \eqref{eq:qr-consistency}, \eqref{eq:nu-convergence}, \eqref{eq:benchmark-max-consistency}, and \eqref{eq:projection-consistency}, \eqref{eq:endpoint-error} gives, for every \(\varepsilon>0\),
\begin{equation}\label{eq:endpoint-diff-consistency}
\Pi_n\!\left(\left|b_n^\pm(f^{(s)},P^{(s)})-\sum_{i=1}^nW_i^{(s)}h_V^\pm(A_i,X_i)\right|>\varepsilon\ \middle|\ \mathcal D_n\right)\longrightarrow0
\end{equation}
in probability.
Hence, for every \(\varepsilon>0\),
\begin{align*}
&\Pi_n\!\left(\bigl|b_n^\pm(f^{(s)},P^{(s)})-b_V^\pm\bigr|>\varepsilon\ \middle|\ \mathcal D_n\right)\\
&\quad\leq\Pi_n\!\left(\left|b_n^\pm(f^{(s)},P^{(s)})-\sum_{i=1}^nW_i^{(s)}h_V^\pm(A_i,X_i)\right|>\frac{\varepsilon}{2}\ \middle|\ \mathcal D_n\right)\\
&\qquad+\Pi_n\!\left(\left|\sum_{i=1}^nW_i^{(s)}h_V^\pm(A_i,X_i)-b_V^\pm\right|>\frac{\varepsilon}{2}\ \middle|\ \mathcal D_n\right)
\longrightarrow0
\end{align*}
in probability by \eqref{eq:hV-weighted-average} and \eqref{eq:endpoint-diff-consistency}.
In \eqref{eq:posterior-interval},
\begin{align*}
\widehat b_V^-&=\inf\left\{t\in\mathbb R:\Pi_n\!\left(b_n^-(f^{(s)},P^{(s)})\leq t\ \middle|\ \mathcal D_n\right)\geq\frac{\alpha}{2}\right\},\\
\widehat b_V^+&=\inf\left\{t\in\mathbb R:\Pi_n\!\left(b_n^+(f^{(s)},P^{(s)})\leq t\ \middle|\ \mathcal D_n\right)\geq1-\frac{\alpha}{2}\right\}.
\end{align*}
Therefore,
\begin{align*}
&\Pr_0\!\left(\bigl|\widehat b_V^--b_V^-\bigr|>\varepsilon\right)\\
&\quad=\Pr_0\bigl(\widehat b_V^-<b_V^--\varepsilon\bigr)
 +\Pr_0\bigl(\widehat b_V^->b_V^-+\varepsilon\bigr)\\
&\quad\leq\Pr_0\!\left\{\Pi_n\!\left(b_n^-(f^{(s)},P^{(s)})<b_V^--\varepsilon\ \middle|\ \mathcal D_n\right)\geq\frac{\alpha}{2}\right\}\\
&\qquad+\Pr_0\!\left\{\Pi_n\!\left(b_n^-(f^{(s)},P^{(s)})\leq b_V^-+\varepsilon\ \middle|\ \mathcal D_n\right)<\frac{\alpha}{2}\right\}\\
&\quad\leq\Pr_0\!\left\{\Pi_n\!\left(\bigl|b_n^-(f^{(s)},P^{(s)})-b_V^-\bigr|>\varepsilon\ \middle|\ \mathcal D_n\right)\geq\frac{\alpha}{2}\right\}\\
&\qquad+\Pr_0\!\left\{\Pi_n\!\left(\bigl|b_n^-(f^{(s)},P^{(s)})-b_V^-\bigr|>\varepsilon\ \middle|\ \mathcal D_n\right)>1-\frac{\alpha}{2}\right\}
\longrightarrow0.
\end{align*}
Similarly, \(\Pr_0\bigl(|\widehat b_V^+-b_V^+|>\varepsilon\bigr)\longrightarrow0\).
Since \(\mathcal V\) is finite, this proves \eqref{eq:consistency}.
\end{proof}

\begin{proof}[Proof of Corollary~\ref{cor:coverage}]
For each \(V\in\mathcal V\), because \(f_0=q_V+r_V\),
\[
f_0(D,X)-f_0(A,X)
=r_V(U,X_d)-f_0(A,X)+q_V(D,X)+\{r_V(D,X)-r_V(U,X_d)\}.
\]
Since \(\tau=\E_0\{f_0(D,X)-f_0(A,X)\}\) by \eqref{eq:target} and \(b_V^\pm=\E_0\{h_V^\pm(A,X)\}\) for \(h_V^\pm\) in the proof of Theorem~\ref{thm:consistency},
\[
\begin{aligned}
\tau-b_V^-
&=\E_0\bigl[\{f_0(D,X)-f_0(A,X)\}-h_V^-(A,X)\bigr]\\
&=\Gamma\E_0\bigl\{L_{r_V}^{\mathrm{obs}}(X_d)\norm{Z^{\mathrm{pol}}-U}_{P_0}\bigr\}
 +\E_0\{r_V(D,X)-r_V(U,X_d)\},\\
b_V^+-\tau
&=\E_0\bigl[h_V^+(A,X)-\{f_0(D,X)-f_0(A,X)\}\bigr]\\
&=\Gamma\E_0\bigl\{L_{r_V}^{\mathrm{obs}}(X_d)\norm{Z^{\mathrm{pol}}-U}_{P_0}\bigr\}
 -\E_0\{r_V(D,X)-r_V(U,X_d)\}.
\end{aligned}
\]
By the assumption of Corollary~\ref{cor:coverage}, \eqref{eq:lipschitz} and \eqref{eq:calibration} give
\[
|r_V(D,X)-r_V(U,X_d)|\leq\Gamma L_{r_V}^{\mathrm{obs}}(X_d)\norm{Z^{\mathrm{pol}}-U}_{P_0}
\]
almost surely, with strict inequality on a set of positive probability.
Hence
\[
\bigl|\E_0\{r_V(D,X)-r_V(U,X_d)\}\bigr|
\leq\E_0\bigl|r_V(D,X)-r_V(U,X_d)\bigr|
<\Gamma\E_0\bigl\{L_{r_V}^{\mathrm{obs}}(X_d)\norm{Z^{\mathrm{pol}}-U}_{P_0}\bigr\},
\]
which gives \(\tau-b_V^->0\) and \(b_V^+-\tau>0\).
Thus, for \(I_{V,1-\alpha}=[\widehat b_V^-,\widehat b_V^+]\) in \eqref{eq:posterior-interval},
\begin{align*}
\Pr_0(\tau\notin I_{V,1-\alpha})
&\leq\Pr_0(\widehat b_V^->\tau)+\Pr_0(\widehat b_V^+<\tau)\\
&\leq\Pr_0\bigl(|\widehat b_V^--b_V^-|>\tau-b_V^-\bigr)+\Pr_0\bigl(|\widehat b_V^+-b_V^+|>b_V^+-\tau\bigr)
\longrightarrow0
\end{align*}
by \eqref{eq:consistency}.
Since \(\widehat V\in\mathcal V_n\subseteq\mathcal V\),
\[
\Pr_0(\tau\notin I_{\widehat V,1-\alpha})
\leq\Pr_0\!\left(\bigcup_{V\in\mathcal V}\{\tau\notin I_{V,1-\alpha}\}\right)
\leq\sum_{V\in\mathcal V}\Pr_0(\tau\notin I_{V,1-\alpha})
\longrightarrow0
\]
because \(\mathcal V\) is a fixed finite family and each term tends to zero.
Therefore, \(\Pr_0(\tau\in I_{\widehat V,1-\alpha})\longrightarrow\nolinebreak 1\).
\end{proof}

\paragraph{Empirical convex hulls.}
Theorem~\ref{thm:consistency} takes each stratum positivity region \(\mathcal H_{x_d}\subseteq\mathcal S_{x_d}\) as known.
For each stratum \(x_d\), let \(\widehat{\mathcal H}_{x_d}\) denote the convex hull of the observed predictors \(\{Z_j:X_{d,j}=x_d\}\).
When each stratum support \(\mathcal S_{x_d}\) is convex and \(\mathcal H_{x_d}=\mathcal S_{x_d}\), we show that \eqref{eq:consistency} continues to hold if \(U_{n,i}\) in \eqref{eq:posterior-center-radius} is obtained by projecting \(Z_i^{\mathrm{pol}}\) onto \(\widehat{\mathcal H}_{X_{d,i}}\) under \(\norm{\cdot}_n\), as in Sections~\ref{sec:simulation} and \ref{sec:application}.

For \(i=1,\ldots,n\), with \(\mathcal H_{x_d}=\mathcal S_{x_d}\), we have \(U_i=\argmin_{v\in\mathcal S_{X_{d,i}}}\norm{Z_i^{\mathrm{pol}}-v}_{P_0}\).
Since \(Z_i\in\widehat{\mathcal H}_{X_{d,i}}\), each \(\widehat{\mathcal H}_{X_{d,i}}\) is nonempty.
By convexity of \(\mathcal S_{x_d}\), \(\widehat{\mathcal H}_{x_d}\subseteq\mathcal S_{x_d}\) almost surely.
Hence, for any \(j\) with \(X_{d,j}=X_{d,i}\), both \((U_{n,i},X_{d,i})\) and \((Z_j,X_{d,i})\) lie in \(\mathcal S\), so \(\norm{Z_i^{\mathrm{pol}}-U_{n,i}}_{P_0}\leq M_*\) and \(\norm{Z_i^{\mathrm{pol}}-Z_j}_{P_0}\leq M_*\).
By \eqref{eq:norm-equiv},
\begin{align*}
\bigl|\norm{Z_i^{\mathrm{pol}}-U_{n,i}}_n-\norm{Z_i^{\mathrm{pol}}-U_{n,i}}_{P_0}\bigr|
&\leq\nu_n\norm{Z_i^{\mathrm{pol}}-U_{n,i}}_{P_0}\leq\nu_n M_*,\\
\bigl|\norm{Z_i^{\mathrm{pol}}-Z_j}_n-\norm{Z_i^{\mathrm{pol}}-Z_j}_{P_0}\bigr|
&\leq\nu_n\norm{Z_i^{\mathrm{pol}}-Z_j}_{P_0}\leq\nu_n M_*.
\end{align*}
Since \(Z_j\in\widehat{\mathcal H}_{X_{d,i}}\), optimality of \(U_i\) on \(\mathcal S_{X_{d,i}}\) under \(\norm{\cdot}_{P_0}\) and optimality of \(U_{n,i}\) on \(\widehat{\mathcal H}_{X_{d,i}}\) under \(\norm{\cdot}_n\) give
\[
\begin{aligned}
\norm{Z_i^{\mathrm{pol}}-U_i}_{P_0}-\nu_n M_*
&\leq\norm{Z_i^{\mathrm{pol}}-U_{n,i}}_{P_0}-\nu_n M_*
\leq\norm{Z_i^{\mathrm{pol}}-U_{n,i}}_n\\
&\leq\norm{Z_i^{\mathrm{pol}}-Z_j}_n
\leq\norm{Z_i^{\mathrm{pol}}-Z_j}_{P_0}+\nu_n M_*\\
&\leq\norm{Z_i^{\mathrm{pol}}-U_i}_{P_0}+\norm{U_i-Z_j}_{P_0}+\nu_n M_*.
\end{aligned}
\]
Taking the minimum over \(j\) with \(X_{d,j}=X_{d,i}\) gives
\[
\begin{aligned}
0\leq\norm{Z_i^{\mathrm{pol}}-U_{n,i}}_{P_0}-\norm{Z_i^{\mathrm{pol}}-U_i}_{P_0}
&\leq\min_{j:\,X_{d,j}=X_{d,i}}\norm{U_i-Z_j}_{P_0}+2\nu_n M_*,\\
\bigl|\norm{Z_i^{\mathrm{pol}}-U_{n,i}}_n-\norm{Z_i^{\mathrm{pol}}-U_i}_{P_0}\bigr|
&\leq\min_{j:\,X_{d,j}=X_{d,i}}\norm{U_i-Z_j}_{P_0}+\nu_n M_*,
\end{aligned}
\]
and, since \(\mathcal S_{X_{d,i}}\) is closed and convex,
\begin{align*}
\norm{U_{n,i}-U_i}_{P_0}^2
&\leq\norm{Z_i^{\mathrm{pol}}-U_{n,i}}_{P_0}^2-\norm{Z_i^{\mathrm{pol}}-U_i}_{P_0}^2\\
&=\bigl(\norm{Z_i^{\mathrm{pol}}-U_{n,i}}_{P_0}+\norm{Z_i^{\mathrm{pol}}-U_i}_{P_0}\bigr)\bigl(\norm{Z_i^{\mathrm{pol}}-U_{n,i}}_{P_0}-\norm{Z_i^{\mathrm{pol}}-U_i}_{P_0}\bigr)\\
&\leq2M_*\!\left(\min_{j:\,X_{d,j}=X_{d,i}}\norm{U_i-Z_j}_{P_0}+2\nu_n M_*\right).
\end{align*}

For any \(\varepsilon>0\), each compact support \(\mathcal S_{x_d}\) can be covered by finitely many relative neighborhoods of points in \(\mathcal S_{x_d}\) with diameter at most \(\varepsilon\) under \(\norm{\cdot}_{P_0}\).
By \eqref{eq:anchor-tail}, the probability that any given neighborhood contains no observed predictor \(Z_j\) with \(X_{d,j}=x_d\) tends to zero, so across the finitely many neighborhoods and strata, every neighborhood contains such a \(Z_j\) with probability tending to one.
On this event, each \(U_i\in\mathcal S_{X_{d,i}}\) lies in one of these neighborhoods and hence within \(\varepsilon\) of some \(Z_j\) with \(X_{d,j}=X_{d,i}\), giving
\[
\max_{i\leq n}\min_{j:\,X_{d,j}=X_{d,i}}\norm{U_i-Z_j}_{P_0}\longrightarrow0
\]
in probability.
Together with \(\nu_n\to0\) in probability by \eqref{eq:nu-convergence}, this gives \eqref{eq:projection-consistency}.
Since \((U_{n,i},X_{d,i})\in\mathcal S\) and, by \eqref{eq:norm-equiv}, \(\norm{Z_i^{\mathrm{pol}}-U_{n,i}}_n\leq(1+\nu_n)\norm{Z_i^{\mathrm{pol}}-U_{n,i}}_{P_0}\leq(1+\nu_n)M_*\), \eqref{eq:endpoint-error} continues to hold.
The remainder of the proof of Theorem~\ref{thm:consistency} therefore establishes \eqref{eq:consistency} for empirical convex hulls.

\section{Construction of polynomial summary spaces}\label{app:selection}
To construct the polynomial dictionary \(\Psi(a,x)\in\mathbb R^M\) in Section~\ref{sec:selection}, we center each coordinate of the continuous predictors \(Z=(A,X_c)\) by its sample mean, scale it by its sample standard deviation, and form all monomials in these standardized coordinates up to a chosen total degree.
Multiplying each monomial by each stratum indicator yields \(\Psi(a,x)\), allowing separate summary coefficients in each discrete covariate stratum as in Section~\ref{sec:polynomial}.
Let \(\boldsymbol\Psi\) denote the \(n\times M\) design matrix with rows \(\Psi(A_i,X_i)^\top\), which we require to have full column rank, and let \(\bar f=(\bar f_1,\ldots,\bar f_n)^\top\) collect the posterior mean fitted responses \(\bar f_i=\E_{\rm post}\{f(A_i,X_i)\}\) in \eqref{eq:summary-path}.
We retain the intercept and linear terms unpenalized in every candidate so that first-order trends are always represented, and apply the adaptive lasso penalty \citep{zou2006adaptive} only to the higher-order terms.
To form the adaptive weights, we compute the unpenalized least-squares coefficients \(\widetilde\beta=(\boldsymbol\Psi^\top\boldsymbol\Psi)^{-1}\boldsymbol\Psi^\top\bar f\) minimizing the squared-error term in \eqref{eq:summary-path}.
We then set the penalty in \eqref{eq:summary-path} to
\[
J(\beta)=\sum_{j}\frac{|\beta_j|}{|\widetilde\beta_j|},
\]
where the sum runs over all higher-order coefficients across strata.

Along the solution path of \eqref{eq:summary-path}, the higher-order monomials with nonzero coefficients can differ across strata.
To maintain a common basis across strata as in Section~\ref{sec:polynomial}, at each step we retain every higher-order monomial that has a nonzero coefficient in any stratum, along with the intercept and all linear terms.
Because these monomials are formed in standardized coordinates, the space they span can depend on the empirical centering and scaling of \(Z\).
However, expanding any monomial in the centered and scaled coordinates produces a linear combination of that monomial and its lower-order divisors (monomials obtained by reducing one or more of its exponents) in the original coordinates, and the same holds when expressing any unstandardized monomial in terms of the standardized coordinates.
We therefore also include all lower-order divisors of each retained monomial, so that the standardized and unstandardized monomials at each step span the same space of functions.
Each resulting monomial set defines a candidate summary space with separate coefficients in each stratum, and combining these spaces with the affine space yields the candidate collection \(\mathcal V_n\).
Because each space in \(\mathcal V_n\) is thus invariant to standardization and determined by a subset of the finitely many monomials in the original coordinates, all such spaces form a fixed finite family \(\mathcal V\) satisfying \(\mathcal V_n\subseteq\mathcal V\) as required in Section~\ref{sec:theory}.

\section{Simulation details and additional results}\label{app:comparators}

\subsection{SoftBART settings}\label{app:sim-softbart}
SoftBART uses 20 trees with the default priors of \citet{linero2018bayesian} for the tree structure, splitting proportions, split bandwidths, and error scale.
Because SoftBART's split locations and bandwidths are calibrated on \([0,1]\), predictors are rescaled linearly using their minima and ranges on the fitting sample; this maps fitting observations to \([0,1]\) while letting out-of-range values extend linearly.
Outcomes are standardized to zero mean and unit variance on the fitting sample, and leaf means are assigned normal priors with standard deviation \(1/\sqrt{20}\) so that the regression ensemble has unit prior variance.

Posterior inference uses two chains initialized from the prior, each with 5,000 warmup and 5,000 saved iterations.
Convergence is monitored across posterior functionals and chains are extended when convergence diagnostics indicate inadequate mixing.

\subsection{Summary-guided extrapolation and comparators}\label{app:sim-summary}
For the five treatments and one continuous covariate in the simulations, the degree-three dictionary in Appendix~\ref{app:selection} contains 84 monomials: the intercept, six linear terms, 21 quadratic terms, and 56 cubic terms.

Using the same posterior draws \(f^{(s)}\) and Bayesian bootstrap weights \(W_1^{(s)},\ldots,W_n^{(s)}\) (\(s=1,\ldots,S\)) as summary-guided extrapolation, direct SoftBART evaluates the policy effect as
\[
\sum_{i=1}^n W_i^{(s)}\{f^{(s)}(D_i,X_i)-f^{(s)}(A_i,X_i)\},
\]
and forms the \(1-\alpha\) interval from the empirical \(\alpha/2\) and \(1-\alpha/2\) quantiles across the \(S\) draws.

The full-response Lipschitz comparator follows the implementation of \citet{koo2026causal}, using the SoftBART specification in Appendix~\ref{app:sim-softbart} and scaling the calibrated Lipschitz constant by \(\Gamma\).

\subsection{Additional simulation results}\label{app:population}
Table~\ref{tab:effect} reports the average proportion of policy assignments \((D_i,X_i)\) remaining inside the empirical convex hull \(\mathcal H\), the true policy effects \(\tau(\delta)\) (evaluated by numerical quadrature in Cases 2 and 3), and the 95\% policy-effect coverage counts and mean interval widths for all three methods across \(\delta\in\{0.25,0.50,0.75,1.00\}\) and \(\Gamma\in\{1,0.5\}\).
Across the 500 datasets, the mean RMSE of the SoftBART posterior mean for the true response function \(f(A,X)\) at the observed predictors is 0.042, 0.060, and 0.042 in Cases 1--3.

Table~\ref{tab:sim-selection} summarizes the polynomial degrees selected by the rule in \eqref{eq:near-best} across all shifts and both values of \(\Gamma\).
Higher-order terms can tighten the residual bound by fitting the observed response more closely, but their estimated contributions to the policy effect become more variable when evaluated far beyond the observed support.
Increasing \(\delta\) shifts the policy further beyond the observed range and magnifies this variability, while reducing \(\Gamma\) scales down the residual bound itself; both changes make simpler summaries preferable.
Accordingly, the selection rule concentrates on the affine baseline in the linear setting, retains nonlinear terms across all shifts in the effect-modification setting (with every selected nonlinear summary including the \(A^{[1]}X\) interaction), and moves from cubic and quadratic toward quadratic and affine summaries in the exponential setting.

\begin{table}[!htbp]
\setlength{\belowcaptionskip}{6pt}
\centering\footnotesize\setlength{\tabcolsep}{2.3pt}
\caption{Support proportions, true policy effects $\tau(\delta)$, and 95\% policy-effect interval results over 500 datasets per setting at $\Gamma=1$ and $\Gamma=0.5$. For each method, entries give the coverage count and mean interval width.}
\label{tab:effect}
\begin{tabular}{@{}llrrrr@{}}
\toprule
Response & Method / quantity & $\delta=0.25$ & $0.50$ & $0.75$ & $1.00$ \\
\midrule
\multicolumn{6}{@{}l}{\emph{Support and true policy effects}} \\
\hspace{0.45em}All settings & In $\mathcal H$ (\%) & 29.4 & 8.4 & 0.5 & 0.0 \\
\hspace{0.45em}Linear & True $\tau(\delta)$ & 1.250 & 2.500 & 3.750 & 5.000 \\
\hspace{0.45em}Effect modification & True $\tau(\delta)$ & 1.533 & 2.989 & 4.332 & 5.609 \\
\hspace{0.45em}Exponential & True $\tau(\delta)$ & 0.535 & 1.223 & 2.106 & 3.239 \\
\midrule
\multicolumn{6}{@{}l}{\emph{Sensitivity parameter $\Gamma=1$ (and direct SoftBART reference)}} \\
\hspace{0.45em}Linear & Summary-guided & 500/500; 0.276 & 499/500; 0.731 & 499/500; 1.355 & 500/500; 2.089 \\
 & Full-response Lipschitz & 500/500; 0.858 & 500/500; 2.320 & 500/500; 4.370 & 500/500; 6.808 \\
 & Direct SoftBART & 74/500; 0.131 & 0/500; 0.336 & 0/500; 0.593 & 0/500; 0.862 \\
\addlinespace[2pt]
\hspace{0.45em}Effect modification & Summary-guided & 500/500; 0.328 & 500/500; 0.932 & 500/500; 1.772 & 498/500; 2.809 \\
 & Full-response Lipschitz & 500/500; 1.036 & 500/500; 2.807 & 500/500; 5.290 & 500/500; 8.236 \\
 & Direct SoftBART & 77/500; 0.149 & 0/500; 0.391 & 0/500; 0.699 & 0/500; 1.015 \\
\addlinespace[2pt]
\hspace{0.45em}Exponential & Summary-guided & 500/500; 0.258 & 499/500; 0.715 & 451/500; 1.368 & 309/500; 2.152 \\
 & Full-response Lipschitz & 500/500; 0.436 & 487/500; 1.155 & 120/500; 2.166 & 1/500; 3.365 \\
 & Direct SoftBART & 53/500; 0.103 & 0/500; 0.236 & 0/500; 0.392 & 0/500; 0.537 \\
\midrule
\multicolumn{6}{@{}l}{\emph{Sensitivity parameter $\Gamma=0.5$}} \\
\hspace{0.45em}Linear & Summary-guided & 499/500; 0.162 & 500/500; 0.422 & 500/500; 0.771 & 500/500; 1.168 \\
 & Full-response Lipschitz & 432/500; 0.449 & 0/500; 1.196 & 2/500; 2.240 & 0/500; 3.463 \\
\addlinespace[2pt]
\hspace{0.45em}Effect modification & Summary-guided & 500/500; 0.200 & 477/500; 0.551 & 301/500; 1.049 & 226/500; 1.646 \\
 & Full-response Lipschitz & 268/500; 0.541 & 4/500; 1.449 & 4/500; 2.711 & 0/500; 4.185 \\
\addlinespace[2pt]
\hspace{0.45em}Exponential & Summary-guided & 490/500; 0.160 & 325/500; 0.435 & 127/500; 0.799 & 33/500; 1.198 \\
 & Full-response Lipschitz & 131/500; 0.235 & 0/500; 0.597 & 0/500; 1.107 & 0/500; 1.704 \\
\bottomrule
\end{tabular}
\end{table}

\begin{table}[!htbp]
\setlength{\belowcaptionskip}{6pt}
\centering\footnotesize\setlength{\tabcolsep}{5pt}
\caption{Selected polynomial summary degrees (affine / quadratic / cubic) out of 500 datasets across policy shifts $\delta$ and sensitivity values $\Gamma$.}
\label{tab:sim-selection}
\begin{tabular}{@{}lcrrrr@{}}
\toprule
Response & $\Gamma$ & $\delta=0.25$ & $0.50$ & $0.75$ & $1.00$ \\
\midrule
Linear & $1$ & 116 / 40 / 344 & 372 / 36 / 92 & 418 / 20 / 62 & 432 / 14 / 54 \\
 & $0.5$ & 387 / 35 / 78 & 437 / 14 / 49 & 448 / 12 / 40 & 450 / 11 / 39 \\
\addlinespace[2pt]
Effect modification & $1$ & 1 / 2 / 497 & 3 / 19 / 478 & 5 / 43 / 452 & 9 / 58 / 433 \\
 & $0.5$ & 3 / 22 / 475 & 12 / 72 / 416 & 30 / 100 / 370 & 46 / 127 / 327 \\
\addlinespace[2pt]
Exponential & $1$ & 2 / 268 / 230 & 43 / 411 / 46 & 93 / 371 / 36 & 137 / 331 / 32 \\
 & $0.5$ & 46 / 415 / 39 & 168 / 309 / 23 & 297 / 191 / 12 & 383 / 114 / 3 \\
\bottomrule
\end{tabular}
\end{table}

\clearpage
\section{Application details and additional results}\label{app:application}

\subsection{Data and implementation details}\label{app:app-details}
Of the 3,142 U.S.\ counties in the 2019 data sources of Section~\ref{sec:application}, $n=3{,}109$ have complete records (217 in the Northeast, 1,055 in the Midwest, 1,418 in the South, and 419 in the West).
Table~\ref{tab:app-cohort} reports summary statistics for the 3,109 counties.

\begin{table}[!htbp]
\setlength{\belowcaptionskip}{6pt}
\centering\footnotesize\setlength{\tabcolsep}{5.2pt}
\caption{Sample means (standard deviations) for the 2019 U.S.\ county cohort overall and by Census region.}
\label{tab:app-cohort}
\begin{tabular}{@{}lrrrrr@{}}
\toprule
 & \multicolumn{1}{c}{All counties} & \multicolumn{1}{c}{Northeast} & \multicolumn{1}{c}{Midwest} & \multicolumn{1}{c}{South} & \multicolumn{1}{c@{}}{West} \\
Variable & \multicolumn{1}{c}{($n=3{,}109$)} & \multicolumn{1}{c}{($n=217$)} & \multicolumn{1}{c}{($n=1{,}055$)} & \multicolumn{1}{c}{($n=1{,}418$)} & \multicolumn{1}{c@{}}{($n=419$)} \\
\midrule
\multicolumn{6}{@{}l}{\emph{Outcome (per 1,000 Medicare beneficiaries)}} \\
\hspace{0.45em}Stroke hospitalization rate & 11.84 (2.70) & 11.23 (2.00) & 11.03 (2.53) & 13.37 (2.11) & 9.03 (1.82) \\
\midrule
\multicolumn{6}{@{}l}{\emph{Exposures ($\mu\mathrm{g}/\mathrm{m}^3$)}} \\
\hspace{0.45em}$\mathrm{BC}$ & 0.32 (0.11) & 0.34 (0.15) & 0.29 (0.10) & 0.35 (0.10) & 0.27 (0.14) \\
\hspace{0.45em}$\mathrm{NH}_4$ & 0.49 (0.19) & 0.36 (0.14) & 0.60 (0.16) & 0.51 (0.13) & 0.21 (0.12) \\
\hspace{0.45em}$\mathrm{NO}_3$ & 0.67 (0.39) & 0.59 (0.25) & 1.08 (0.30) & 0.46 (0.19) & 0.43 (0.35) \\
\hspace{0.45em}$\mathrm{OM}$ & 2.79 (0.92) & 2.26 (0.37) & 2.44 (0.29) & 2.99 (0.67) & 3.29 (1.90) \\
\hspace{0.45em}$\mathrm{SO}_4$ & 1.29 (0.50) & 1.09 (0.33) & 1.24 (0.38) & 1.61 (0.31) & 0.47 (0.17) \\
\midrule
\multicolumn{6}{@{}l}{\emph{Continuous covariates (\%)}} \\
\hspace{0.45em}Poverty rate & 15.18 (6.11) & 11.75 (3.57) & 12.68 (4.71) & 17.93 (6.37) & 13.94 (5.35) \\
\hspace{0.45em}Unemployment rate & 5.72 (2.77) & 5.44 (1.34) & 4.47 (2.45) & 6.68 (2.76) & 5.76 (2.87) \\
\hspace{0.45em}Adult smoking prevalence & 21.31 (4.12) & 19.26 (3.55) & 21.33 (3.51) & 22.63 (4.02) & 17.87 (3.68) \\
\hspace{0.45em}Black residents & 9.41 (14.53) & 6.00 (7.29) & 2.77 (4.65) & 17.17 (18.03) & 1.66 (2.06) \\
\bottomrule
\end{tabular}
\end{table}

For the five exposures and four continuous covariates, the degree-two dictionary in Section~\ref{sec:app-methods} contains 55 monomials per region (the intercept, nine linear terms, and 45 quadratic and pairwise interaction terms), giving 220 coefficients across the four Census regions.
Applying the candidate construction in Appendix~\ref{app:selection}, which retains all 40 regional intercepts and linear terms in every candidate, yields 47 candidate summary spaces in the full-cohort fit.

In the policy analysis, the full-response Lipschitz comparator follows the practical implementation for the real-data application in \citet{koo2026causal}.

In each holdout split in Section~\ref{sec:app-holdout}, let \(\mathcal T_{\mathrm{out}}\) index the held-out counties, and for each \(i\in\mathcal T_{\mathrm{out}}\) let \((U_{n,i},X_{d,i})\) denote the projection of \(Z_i=(A_i,X_{c,i})\) onto \(\mathcal H_{X_{d,i}}\), the convex hull of the training counties in region \(X_{d,i}\), under the norm \(\norm{\cdot}_n\) standardized on the training counties.
For each joint posterior draw \((f,P)\) from the training fit, with \(q\) and \(\widehat L_V^{\mathrm{obs}}(x_d)\) obtained via \eqref{eq:posterior-projection}--\eqref{eq:posterior-median-benchmark}, summary-guided extrapolation bounds the held-out average mean response \(|\mathcal T_{\mathrm{out}}|^{-1}\sum_{i\in\mathcal T_{\mathrm{out}}}f(A_i,X_i)\) by
\[
\frac{1}{|\mathcal T_{\mathrm{out}}|}
\sum_{i\in\mathcal T_{\mathrm{out}}}
\Bigl[
f(U_{n,i},X_{d,i})
+\{q(A_i,X_i)-q(U_{n,i},X_{d,i})\}
\pm\Gamma\widehat L_V^{\mathrm{obs}}(X_{d,i})
\norm{Z_i-U_{n,i}}_n
\Bigr],
\]
forming the \(1-\alpha\) interval from the empirical \(\alpha/2\) and \(1-\alpha/2\) quantiles of the lower and upper bounds as in \eqref{eq:posterior-interval} and selecting the summary space via \eqref{eq:selection-loss}--\eqref{eq:near-best}.
Using the same posterior draws of \(f\), direct SoftBART forms its \(1-\alpha\) interval from the empirical \(\alpha/2\) and \(1-\alpha/2\) quantiles of \(|\mathcal T_{\mathrm{out}}|^{-1}\sum_{i\in\mathcal T_{\mathrm{out}}}f(A_i,X_i)\), while the full-response Lipschitz comparator applies \eqref{eq:posterior-interval} to the bounds \(|\mathcal T_{\mathrm{out}}|^{-1}\sum_{i\in\mathcal T_{\mathrm{out}}}\{f(U_{n,i},X_{d,i})\pm\Gamma\widehat L_f^{\mathrm{obs}}(X_{d,i})\norm{Z_i-U_{n,i}}_n\}\), with \(\widehat L_f^{\mathrm{obs}}(x_d)\) calibrated from training-sample slopes of \(f\) via \eqref{eq:posterior-benchmark}--\eqref{eq:posterior-median-benchmark}.
\FloatBarrier

\subsection{Additional application results}\label{app:app-results}
Table~\ref{tab:app-full-policy} gives the 95\% policy-effect intervals corresponding to Figure~\ref{fig:app-policy} at \(\Gamma=1\), together with sensitivity results at \(\Gamma=2\).
At \(\Gamma=2\), both extrapolation methods produce wider intervals and the joint-reduction intervals also include zero, while summary-guided intervals remain 15\% to 65\% narrower than full-response Lipschitz intervals across all 20 policies.

We measure summary fit by \(R^2\), the posterior mean of \(1-\E_P[\{f(A,X)-q(A,X)\}^2]/\allowbreak\E_P[\{f(A,X)-\E_P f(A,X)\}^2]\) across joint draws of \((f,P)\).
On the observed sample, \(R^2\) is \(0.949\) for the fixed affine summary containing only regional intercepts and linear main effects, \(0.981\) for the full degree-two dictionary, and \(0.968\text{--}0.976\) for the quadratic summaries selected across the 20 policies and \(\Gamma\in\{1,2\}\) (Table~\ref{tab:app-candidates}).
As in Appendix~\ref{app:population}, larger exposure reductions and the smaller sensitivity value \(\Gamma=1\) lead the selection rule to prune more quadratic terms, reducing the summary from 17--19 quadratic terms per region at small joint reductions to seven core terms (including \(\mathrm{BC}\times\mathrm{SO}_4\), \(\mathrm{NO}_3^2\), and \(\mathrm{SO}_4\times\text{Black}\)) under 45\%--50\% joint reductions at \(\Gamma=1\).
Table~\ref{tab:app-policy-sensitivity} compares the policy-effect intervals produced at \(\Gamma=1\) by our data-adaptive summary selection rule with those obtained by always using this fixed affine summary as the basis for extrapolation.
Across all 20 policies, data-adaptive summary selection reduces interval width by 9\% to 11\%.

Table~\ref{tab:app-holdout-supp} extends this comparison between data-adaptive summary selection and the fixed affine summary to the ten holdout validation splits in Section~\ref{sec:app-holdout}, where the average outcome on the held-out counties is observed.
Across all ten splits, both summaries cover the observed held-out mean, while data-adaptive summary selection yields 3\% to 13\% narrower 95\% intervals than the fixed affine summary.

\begin{table}[!htbp]
\setlength{\belowcaptionskip}{6pt}
\centering\footnotesize\setlength{\tabcolsep}{4.6pt}
\caption{County-level policy-effect 95\% intervals (stroke hospitalizations per 1,000 Medicare beneficiaries) across the 20 exposure-reduction policies in 2019 ($n=3{,}109$). Here In $\mathcal H$ (\%) is the percentage of counties whose policy-assigned predictor values $(D_i,X_i)$ remain in the within-region convex hull $\mathcal H$.}
\label{tab:app-full-policy}
\begin{tabular}{@{}lrccccc@{}}
\toprule
 & & & \multicolumn{2}{c}{Summary-guided} & \multicolumn{2}{c@{}}{Full-response Lipschitz} \\
\cmidrule(lr){4-5}\cmidrule(l){6-7}
Reduction & In $\mathcal H$ (\%) & Direct SoftBART & $\Gamma=1$ & $\Gamma=2$ & $\Gamma=1$ & $\Gamma=2$ \\
\midrule
\multicolumn{7}{@{}l}{All five exposures} \\
\quad $5\%$ & 39.0 & [$-$0.17,$-$0.09] & [$-$0.23,$-$0.04] & [$-$0.29,0.01] & [$-$0.38,0.11] & [$-$0.57,0.30] \\
\quad $10\%$ & 32.2 & [$-$0.35,$-$0.18] & [$-$0.47,$-$0.07] & [$-$0.58,0.04] & [$-$0.52,0.04] & [$-$0.74,0.27] \\
\quad $15\%$ & 24.9 & [$-$0.52,$-$0.28] & [$-$0.73,$-$0.11] & [$-$0.92,0.07] & [$-$0.72,0.02] & [$-$1.01,0.32] \\
\quad $20\%$ & 17.8 & [$-$0.70,$-$0.40] & [$-$1.02,$-$0.15] & [$-$1.30,0.12] & [$-$0.96,0.00] & [$-$1.36,0.40] \\
\quad $25\%$ & 11.3 & [$-$0.90,$-$0.53] & [$-$1.34,$-$0.18] & [$-$1.73,0.20] & [$-$1.21,0.01] & [$-$1.75,0.55] \\
\quad $30\%$ & 6.5 & [$-$1.10,$-$0.66] & [$-$1.70,$-$0.21] & [$-$2.21,0.30] & [$-$1.49,0.05] & [$-$2.20,0.75] \\
\quad $35\%$ & 3.5 & [$-$1.32,$-$0.78] & [$-$2.08,$-$0.22] & [$-$2.72,0.42] & [$-$1.82,0.11] & [$-$2.71,1.01] \\
\quad $40\%$ & 1.9 & [$-$1.54,$-$0.89] & [$-$2.48,$-$0.21] & [$-$3.28,0.56] & [$-$2.19,0.18] & [$-$3.30,1.29] \\
\quad $45\%$ & 0.6 & [$-$1.78,$-$0.98] & [$-$2.90,$-$0.16] & [$-$3.91,0.76] & [$-$2.56,0.28] & [$-$3.90,1.62] \\
\quad $50\%$ & 0.0 & [$-$2.01,$-$1.06] & [$-$3.34,$-$0.14] & [$-$4.56,0.97] & [$-$2.96,0.40] & [$-$4.56,2.00] \\
\addlinespace
\multicolumn{7}{@{}l}{$\mathrm{SO}_4$ alone} \\
\quad $5\%$ & 28.9 & [$-$0.16,$-$0.08] & [$-$0.22,$-$0.02] & [$-$0.29,0.04] & [$-$0.32,0.19] & [$-$0.54,0.40] \\
\quad $10\%$ & 14.3 & [$-$0.31,$-$0.15] & [$-$0.46,$-$0.02] & [$-$0.61,0.12] & [$-$0.46,0.19] & [$-$0.73,0.46] \\
\quad $15\%$ & 4.7 & [$-$0.48,$-$0.23] & [$-$0.72,0.00] & [$-$0.98,0.23] & [$-$0.62,0.24] & [$-$1.00,0.63] \\
\quad $20\%$ & 2.2 & [$-$0.66,$-$0.31] & [$-$1.00,0.03] & [$-$1.37,0.37] & [$-$0.80,0.34] & [$-$1.32,0.85] \\
\quad $25\%$ & 1.0 & [$-$0.85,$-$0.39] & [$-$1.28,0.06] & [$-$1.78,0.51] & [$-$1.00,0.44] & [$-$1.67,1.11] \\
\quad $30\%$ & 0.7 & [$-$1.05,$-$0.46] & [$-$1.58,0.10] & [$-$2.20,0.67] & [$-$1.20,0.56] & [$-$2.03,1.39] \\
\quad $35\%$ & 0.5 & [$-$1.26,$-$0.52] & [$-$1.87,0.14] & [$-$2.63,0.82] & [$-$1.42,0.69] & [$-$2.41,1.69] \\
\quad $40\%$ & 0.2 & [$-$1.46,$-$0.56] & [$-$2.18,0.18] & [$-$3.07,0.99] & [$-$1.63,0.83] & [$-$2.80,2.00] \\
\quad $45\%$ & 0.0 & [$-$1.66,$-$0.60] & [$-$2.48,0.22] & [$-$3.51,1.16] & [$-$1.85,0.97] & [$-$3.20,2.31] \\
\quad $50\%$ & 0.0 & [$-$1.85,$-$0.64] & [$-$2.79,0.27] & [$-$3.96,1.34] & [$-$2.08,1.11] & [$-$3.61,2.64] \\
\bottomrule
\end{tabular}
\end{table}

\begin{table}[!htbp]
\setlength{\belowcaptionskip}{6pt}
\centering\footnotesize\setlength{\tabcolsep}{3.8pt}
\renewcommand{\arraystretch}{1.15}
\caption{Fixed affine baseline and quadratic summary spaces selected across the 20 exposure-reduction policies for $\Gamma\in\{1,2\}$. Each space includes regional intercepts, linear terms, and the listed quadratic terms across the four Census regions. Abbreviations: Pov, poverty rate; Unemp, unemployment rate; Smok, adult smoking prevalence; Black, proportion of Black residents. Here Coefs.\ is the total number of summary coefficients across the four regions, Quad.\ is the number of quadratic terms per region, and $R^2$ is the posterior mean proportion of variance in $f(A,X)$ explained on the observed sample.}
\label{tab:app-candidates}
\begin{tabular}{@{}rrlp{0.33\textwidth}p{0.39\textwidth}@{}}
\toprule
Coefs. & Quad. & $R^2$ & {\raggedright Policies\par} & {\raggedright Quadratic terms\par} \\
\midrule
40 & 0 & 0.949 & {\raggedright None (fixed affine summary)\par} & {\raggedright None (regional intercepts and linear terms)\par} \\
68 & 7 & 0.968 & {\raggedright Joint $45\%\text{--}50\%$ ($\Gamma=1$)\par} & {\raggedright $\mathrm{BC}\times\mathrm{SO}_4$, $\mathrm{NH}_4\times\text{Unemp}$, $\mathrm{NO}_3^2$, $\mathrm{SO}_4\times\text{Black}$, $\text{Unemp}^2$, $\text{Smok}^2$, $\text{Black}^2$\par} \\
72 & 8 & 0.970 & {\raggedright Joint $40\%$, $\mathrm{SO}_4$ $10\%\text{--}50\%$ ($\Gamma=1$)\par} & {\raggedright As above, plus $\mathrm{NH}_4\times\text{Smok}$\par} \\
76 & 9 & 0.971 & {\raggedright Joint $35\%$ ($\Gamma=1$); $\mathrm{SO}_4$ $20\%\text{--}50\%$ ($\Gamma=2$)\par} & {\raggedright As above, plus $\mathrm{NH}_4\times\mathrm{NO}_3$\par} \\
100 & 15 & 0.974 & {\raggedright Joint $45\%\text{--}50\%$ ($\Gamma=2$)\par} & {\raggedright As above, plus $\mathrm{BC}^2$, $\mathrm{BC}\times\mathrm{NH}_4$, $\mathrm{BC}\times\mathrm{NO}_3$, $\mathrm{NO}_3\times\mathrm{SO}_4$, $\mathrm{SO}_4\times\text{Unemp}$, $\text{Pov}^2$\par} \\
104 & 16 & 0.975 & {\raggedright Joint $15\%\text{--}30\%$, $\mathrm{SO}_4$ $5\%$ ($\Gamma=1$); Joint $30\%\text{--}40\%$, $\mathrm{SO}_4$ $10\%\text{--}15\%$ ($\Gamma=2$)\par} & {\raggedright As above, plus $\mathrm{SO}_4\times\text{Smok}$\par} \\
108 & 17 & 0.975 & {\raggedright Joint $5\%$ ($\Gamma=1$)\par} & {\raggedright As above, plus $\mathrm{NH}_4\times\mathrm{SO}_4$\par} \\
112 & 18 & 0.976 & {\raggedright Joint $10\%$ ($\Gamma=1$)\par} & {\raggedright As above, plus $\mathrm{NO}_3\times\text{Smok}$\par} \\
116 & 19 & 0.976 & {\raggedright Joint $5\%\text{--}25\%$, $\mathrm{SO}_4$ $5\%$ ($\Gamma=2$)\par} & {\raggedright As above, plus $\mathrm{OM}\times\text{Smok}$\par} \\
\bottomrule
\end{tabular}
\end{table}

\begin{table}[!htbp]
\setlength{\belowcaptionskip}{6pt}
\centering\footnotesize\setlength{\tabcolsep}{6pt}
\caption{County-level policy-effect 95\% intervals and interval widths (stroke hospitalizations per 1,000 Medicare beneficiaries, $\Gamma=1$) comparing data-adaptive summary selection with the fixed affine summary (regional intercepts and linear main effects only) across all 20 exposure-reduction policies.}
\label{tab:app-policy-sensitivity}
\begin{tabular}{@{}lcr@{\hspace{12pt}}cr@{}}
\toprule
 & \multicolumn{2}{c@{\hspace{12pt}}}{Data-adaptive summary} & \multicolumn{2}{c@{}}{Fixed affine summary} \\
\cmidrule(r{12pt}){2-3}\cmidrule{4-5}
Reduction & Interval & Width & Interval & Width \\
\midrule
\multicolumn{5}{@{}l}{All five exposures} \\
\quad $5\%$ & [$-$0.23,$-$0.04] & 0.19 & [$-$0.24,$-$0.03] & 0.22 \\
\quad $10\%$ & [$-$0.47,$-$0.07] & 0.40 & [$-$0.49,$-$0.05] & 0.44 \\
\quad $15\%$ & [$-$0.73,$-$0.11] & 0.62 & [$-$0.77,$-$0.08] & 0.69 \\
\quad $20\%$ & [$-$1.02,$-$0.15] & 0.88 & [$-$1.08,$-$0.10] & 0.98 \\
\quad $25\%$ & [$-$1.34,$-$0.18] & 1.16 & [$-$1.42,$-$0.11] & 1.31 \\
\quad $30\%$ & [$-$1.70,$-$0.21] & 1.49 & [$-$1.80,$-$0.13] & 1.67 \\
\quad $35\%$ & [$-$2.08,$-$0.22] & 1.86 & [$-$2.20,$-$0.13] & 2.07 \\
\quad $40\%$ & [$-$2.48,$-$0.21] & 2.27 & [$-$2.63,$-$0.11] & 2.52 \\
\quad $45\%$ & [$-$2.90,$-$0.16] & 2.73 & [$-$3.08,$-$0.08] & 3.00 \\
\quad $50\%$ & [$-$3.34,$-$0.14] & 3.21 & [$-$3.55,$-$0.03] & 3.52 \\
\addlinespace
\multicolumn{5}{@{}l}{$\mathrm{SO}_4$ alone} \\
\quad $5\%$ & [$-$0.22,$-$0.02] & 0.20 & [$-$0.24,$-$0.02] & 0.23 \\
\quad $10\%$ & [$-$0.46,$-$0.02] & 0.45 & [$-$0.51,$-$0.02] & 0.49 \\
\quad $15\%$ & [$-$0.72,0.00] & 0.72 & [$-$0.81,0.00] & 0.80 \\
\quad $20\%$ & [$-$1.00,0.03] & 1.03 & [$-$1.12,0.02] & 1.14 \\
\quad $25\%$ & [$-$1.28,0.06] & 1.34 & [$-$1.45,0.05] & 1.50 \\
\quad $30\%$ & [$-$1.58,0.10] & 1.67 & [$-$1.79,0.07] & 1.86 \\
\quad $35\%$ & [$-$1.87,0.14] & 2.01 & [$-$2.14,0.10] & 2.24 \\
\quad $40\%$ & [$-$2.18,0.18] & 2.35 & [$-$2.49,0.14] & 2.63 \\
\quad $45\%$ & [$-$2.48,0.22] & 2.70 & [$-$2.85,0.17] & 3.02 \\
\quad $50\%$ & [$-$2.79,0.27] & 3.06 & [$-$3.21,0.21] & 3.42 \\
\bottomrule
\end{tabular}
\end{table}

\begin{table}[!htbp]
\setlength{\belowcaptionskip}{6pt}
\centering\footnotesize\setlength{\tabcolsep}{6pt}
\caption{Holdout validation 95\% intervals and interval widths (stroke hospitalizations per 1,000 Medicare beneficiaries, $\Gamma=1$) comparing data-adaptive summary selection with the fixed affine summary (regional intercepts and linear main effects only) across the ten holdout splits in Section~\ref{sec:app-holdout}. Observed mean is the average stroke hospitalization rate across the held-out counties.}
\label{tab:app-holdout-supp}
\begin{tabular}{@{}lr@{\hspace{12pt}}cr@{\hspace{12pt}}cr@{}}
\toprule
 & Observed & \multicolumn{2}{c@{\hspace{12pt}}}{Data-adaptive summary} & \multicolumn{2}{c@{}}{Fixed affine summary} \\
\cmidrule(r{12pt}){3-4}\cmidrule{5-6}
Holdout split & mean & Interval & Width & Interval & Width \\
\midrule
\multicolumn{6}{@{}l}{Highest-third component holdouts ($1{,}037$ held-out counties)} \\
\quad $\mathrm{BC}$ & 13.11 & [11.20,16.04] & 4.84 & [11.00,16.56] & 5.56 \\
\quad $\mathrm{NH}_4$ & 12.50 & [11.63,15.59] & 3.96 & [11.26,15.59] & 4.32 \\
\quad $\mathrm{NO}_3$ & 11.41 & [7.92,16.19] & 8.26 & [7.48,17.03] & 9.55 \\
\quad $\mathrm{OM}$ & 13.01 & [9.72,15.75] & 6.03 & [9.51,16.40] & 6.89 \\
\quad $\mathrm{SO}_4$ & 13.66 & [12.17,16.39] & 4.22 & [11.96,16.57] & 4.61 \\
\addlinespace
\multicolumn{6}{@{}l}{Lowest-$20\%$ $\mathrm{BC}$ holdouts ($622$ held-out counties)} \\
\quad Train $>20\%$ & 9.69 & [8.89,11.54] & 2.65 & [8.80,11.75] & 2.95 \\
\quad Train $>25\%$ & 9.69 & [8.37,12.07] & 3.70 & [8.25,12.24] & 3.99 \\
\quad Train $>30\%$ & 9.69 & [7.63,12.76] & 5.13 & [7.67,13.10] & 5.43 \\
\quad Train $>35\%$ & 9.69 & [7.56,13.55] & 5.99 & [7.59,13.87] & 6.29 \\
\quad Train $>40\%$ & 9.69 & [7.83,13.69] & 5.85 & [7.96,13.99] & 6.02 \\
\bottomrule
\end{tabular}
\end{table}
\FloatBarrier

\end{document}